%% file: main.tex
\documentclass{article}
\usepackage[T1]{fontenc}
\usepackage{PRIMEarxiv}
\usepackage{times}
\usepackage{helvet}
\usepackage{courier}
\usepackage{url}
\usepackage{caption}
\usepackage{graphicx}
\usepackage{natbib}
\usepackage{hyperref}
\setcitestyle{authoryear,square}
\hypersetup{hidelinks}
\usepackage{amsmath,amssymb,amsthm}
\usepackage{algorithm}
\usepackage{algpseudocode}
\usepackage{flafter}
\usepackage{tikz}
\usepackage{array}
\usepackage{booktabs}
\usepackage{needspace}
\usetikzlibrary{arrows.meta,positioning,calc,decorations.pathreplacing}

\newtheorem{theorem}{Theorem}[section]
\newtheorem{proposition}[theorem]{Proposition}
\newtheorem{lemma}[theorem]{Lemma}
\newtheorem{corollary}[theorem]{Corollary}
\newtheorem{claim}[theorem]{Claim}
\theoremstyle{definition}
\newtheorem{definition}[theorem]{Definition}
\theoremstyle{plain}
\newtheorem{restatedlemma}{Lemma}
\newenvironment{repeatedlemma}[1]
 {\renewcommand{\therestatedlemma}{\ref*{#1}}\begin{restatedlemma}}
 {\end{restatedlemma}}
\newtheorem{appendixlemma}{Lemma}

\newcommand{\WF}{\operatorname{WF}}
\newcommand{\ceil}[1]{\left\lceil #1\right\rceil}
\newcommand{\floor}[1]{\left\lfloor #1\right\rfloor}
\newcommand{\val}{\operatorname{val}}
\newcommand{\rank}{\operatorname{rank}}
\tikzset{
 proofbox/.style={draw=black!65,rounded corners=1mm,align=center,
   fill=black!3,inner sep=5pt,font=\small},
 proofarrow/.style={-{Latex[length=2mm]},semithick},
 proofaccent/.style={fill=black!9,draw=black,thick}
}

\title{EFX and PO Allocation Exists for Two Types of Chores}
\author{
 Vladimir Davidiuk\\ St. Petersburg State University
 \And Yuriy Dementiev\\ St. Petersburg State University
    \\ St. Petersburg Department of Steklov Mathematical Institute of Russian Academy of Sciences
 \And Artur Ignatiev\\ St. Petersburg State University
    \\ St. Petersburg Department of Steklov Mathematical Institute of Russian Academy of Sciences
}

\date{}
\begin{document}
\maketitle
\begin{abstract}
We study allocations satisfying envy-freeness up to any item (EFX)
and Pareto optimality (PO) under additive valuations. Such allocations
are known to exist for two types of goods (Davidiuk et al.\ 2026).
For two types of chores, EFX existence was established, while the
joint existence of EFX and PO was left open (Aziz et al.\ 2023).
We resolve this question by proving that EFX and PO allocations
always exist for two types of chores with strictly positive costs
and can be computed in quasilinear time. We further extend both
guarantees to the mixed setting with one type of goods and one type
of chores, where every agent values goods positively and chores
negatively.
\end{abstract}
\input{01_introduction}
\input{02_efficiency}
\input{03_path}

\input{04_crossing_and_completion}
\input{05_mixed}
\input{06_conclusion}

\section{Acknowledgments}
\emph{Vladimir Davidiuk:} Research is supported by PJSC «Gazprom Neft», 
aggr. ~\#$\Gamma\Pi$H-26/03000/00502/P.

\bibliography{references}
\bibliographystyle{apalike-doi}
\end{document}

%% file: 01_introduction.tex

\section{Introduction}
\label{sec:intro}

We study the fair allocation of indivisible \emph{chores} among agents
with additive costs. Each agent's cost for a bundle is the sum of its
costs for the individual tasks. Such problems arise when households
share cleaning and cooking duties or teams divide undesirable work
shifts and administrative responsibilities. A useful allocation must
account for differences in the burdens that agents associate with
these tasks. \emph{Envy-freeness} (EF) asks that no agent prefer another
agent's bundle to its own, but even a single positive-cost chore makes
this impossible for two agents. The standard relaxations are
\emph{envy-freeness up to one chore} (EF1), which permits the removal
of a suitable chore from the envious agent's own bundle, and
\emph{envy-freeness up to any chore} (EFX), which requires every such
removal to eliminate envy. These chore formulations appear
in Aziz et al.~\citeyearpar{aziz-goods-chores22}. We also require \emph{Pareto optimality} (PO),
meaning that no reallocation may reduce an agent's cost without
increasing someone else's.

These relaxations were first studied for \emph{goods}. EF1 is implicit
in Lipton et al.~\citeyearpar{lipton-approx-fair04} and was explicitly formulated by Budish~\citeyearpar{budish-ceei10}, while EFX
was introduced by Caragiannis et al.~\citeyearpar{caragiannis-nash16}. In the goods setting, these
notions remove an item from the \emph{envied} bundle, rather than from
the envious agent's own bundle. This change in the direction of
deletion is central when moving from goods to chores.

A round-robin procedure guarantees EF1 for \emph{additive chores},
but achieving efficiency at the same time required
additional ideas. Early positive results established EF1+PO for
bi-valued costs, where every cost belongs to a common pair of positive
values, in independent work by Ebadian, Peters, and Shah~\citeyearpar{ebadian-easy-hard22} and Garg, Murhekar, and Qin~\citeyearpar{garg-bivalued22}.
Mahara~\citeyearpar{mahara-ef1-fpo26} subsequently established EF1 together with
\emph{fractional Pareto optimality} (fPO) for arbitrary additive
chore costs.
Here fPO excludes Pareto improvements even when chores may be split
fractionally, and is therefore stronger than PO. Thus, the existence
of fair and efficient chore allocations is settled for EF1, while
the stronger EFX requirement raises a different question.

One natural restriction groups chores into \emph{two types},
with each agent assigning a single cost to all chores of each type.
Unlike bi-valued costs, this allows arbitrary cost pairs across agents.
Aziz et al.~\citeyearpar{aziz-two-chores23} established polynomial-time algorithms for EFX and
EF1+fPO in this setting. They also showed that EFX and fPO can be
incompatible, leaving EFX+PO open. Under their EFX convention, which
tests positive-cost deletions, zero costs allow EFX+fPO through
zero-cost assignments and balancing the remaining type. The remaining
question concerns strictly positive costs, which are our focus.

He and Tao~\citeyearpar{he-tao-efx26} recently disproved universal EFX existence for
\emph{additive chores}. For every $n\geq4$, they construct an
instance with three chore types and two agent types that
admits no EFX allocation. They also show that EFX and PO can be
incompatible when all costs are strictly positive, even when the
costs belong to a common pair $\{1,r\}$. Their latter construction
again uses three chore types. Consequently, restricting the
number of cost values to two does not by itself guarantee EFX+PO.
These results motivate identifying structural conditions that ensure
both EFX and PO.

\subsection{Our Contribution}

We prove that every instance with two types of indivisible
chores and strictly positive additive costs admits a complete EFX+PO
allocation. For $n$ agents and $m$ chores, our algorithm runs in
$O(n\log n+\log m)$ time. This resolves the open question of Aziz et al.~\citeyearpar{aziz-two-chores23}
affirmatively in the remaining strictly positive case. Together with
the three-type impossibility result of He and Tao~\citeyearpar{he-tao-efx26}, our theorem gives
a sharp boundary for a guarantee based only on the number of chore types. Two types always admit EFX+PO, whereas three types can
already rule out EFX for $n\geq4$. In particular, the obstruction for
positive bi-valued chores does not extend to instances with only two
types. The distinction between integral and fractional
efficiency remains essential, since EFX+fPO can fail even with two
types.


Our starting point is the two-type \emph{goods} construction of
Davidiuk et al.~\citeyearpar{davidiuk-two-goods26}. It orders agents by relative value and considers PO
allocations with only $A$ before a pivot, only $B$ after it, and
possibly both at the pivot. If the search finds no EFX allocation,
a change in the direction of envy identifies where to redistribute
one type. The PO guarantee then uses the pivot's relative value to
bound the amount of $A$ held after the pivot. With the numbers in
Table~\ref{tab:intro-comparison} interpreted as positive utilities,
this goods construction returns $(2A,A+B,2B)$.

For chores, mutually beneficial exchanges run in the opposite
direction, so the goods construction requires a new efficiency
argument. Consider the instance and allocations in
Table~\ref{tab:intro-comparison}.

\begin{table}[htbp]
\centering
\caption{Two EFX allocations of three $A$ and three $B$ chores.
Allocation $X$ strictly reduces every agent's cost relative
to $Y$, so $Y$ is not PO.}
\label{tab:intro-comparison}
\begin{tabular}{@{}ccccc@{}}
\toprule
Agent $i$ & $c_i(A)$ & $c_i(B)$ & $X_i$ & $Y_i$\\
\midrule
1 & 2 & 1 & $2B$ & $A+B$\\
2 & 2 & 4 & $B$ & $A+B$\\
3 & 2 & 6 & $3A$ & $A+B$\\
\bottomrule
\end{tabular}
\end{table}

Identical bundles make $Y$ EFX, but $X$, which is also EFX,
reduces every agent's cost from $(3,6,8)$ to $(2,4,6)$.
Thus $Y$ is not PO. The agents' relative costs differ:
agent~1 finds one $A$ more costly than one $B$, whereas
agent~3 regards one $B$ as equivalent to three $A$ chores.

Our efficiency condition uses these individual costs.
After ordering agents by their cost ratios, we require that
each agent before the pivot hold $A$ chores whose total cost
is less than that of one $B$ chore, according to its own costs.
After the pivot, the analogous requirement applies to
its $B$ chores relative to one $A$ chore. We call such
allocations \emph{proper} and prove that they are PO.
In the example, $X$ is proper with pivot~3, while $Y$ violates
agent~1's bound. There are no agents after this pivot.

To obtain both EFX and this efficiency certificate for chores, we
balance the $B$ counts before a pivot and allocate $A$ by water
filling at the pivot's cost ratio. An internal step moves one $B$
chore to the pivot and recomputes water filling. In the example,
this changes $X$ into $Y$. Our central lemma shows that, whenever
a proper allocation is followed by one that violates an individual
bound, the preceding allocation is already EFX. Together with the
endpoint lemmas, this permits binary search over pivot segments
and then within a segment. A step that violates the efficiency
condition supplies a stopping certificate, and the algorithm returns
the preceding allocation.

We also prove EFX+PO existence for \emph{mixed goods and chores}
when there is one common good type and one common chore type, with
strictly positive good values and strictly negative chore values
for every agent. Following Aziz et al.~\citeyearpar{aziz-goods-chores22}, EFX requires both that
deleting any good from another agent's bundle eliminate envy and
that deleting any own chore do so. One branch of the proof reduces
the problem to two types of goods through complement counts, while
the other constructs an allocation directly. The algorithm has the
same running-time bound. Combined with the two type goods theorem
of Davidiuk et al.~\citeyearpar{davidiuk-two-goods26}, this settles EFX+PO existence for two types
with any nonzero sign pattern shared
by all agents. Agents may disagree on relative values, but agree
on the sign of each type.

\subsection{Additional Related Works}

\paragraph{Chores: exact guarantees in restricted domains.}
Exact EFX can be combined with efficiency for additive chores under
several restrictions besides a common partition into types.
Garg, Murhekar, and Qin~\citeyearpar{garg-efficient-chores23} obtain EFX+fPO for three agents with bi-valued costs.
Lin, Wu, and Zhou~\citeyearpar{lin-bivalued-efx25} obtain EFX+fPO for any number of agents when costs belong
to $\{1,2\}$. Tao et al.~\citeyearpar{tao-binary-chores25} establish EFX+PO for binary additive
costs in $\{0,1\}$. These results concern restrictions on agents
or numerical costs, rather than the number of chore types.

Kobayashi, Mahara, and Sakamoto~\citeyearpar{kobayashi-matching25} give polynomial-time EFX algorithms for additive chores
when $m\leq2n$, when all but one agent have the same ordering of chores by cost,
and for three agents with personalized bi-valued costs. In the
last case, each agent may have its own pair of cost values and
its own partition of chores. Lin, Wu, and Zhou~\citeyearpar{lin-restricted-chores26} establish EFX and
maximin-share fairness simultaneously for restricted additive
costs $c_i(e)\in\{0,c(e)\}$, together with a factor-two guarantee
for total social cost. That efficiency measure is distinct from PO.
He and Tao~\citeyearpar{he-tao-efx26} also prove EFX existence for four agents with bi-valued
chore costs. A recent preprint by Zhang~\citeyearpar{zhang-three-chores26} gives computer-assisted EFX existence proofs
for three agents and seven or eight chores with arbitrary
nonnegative additive costs.

Relaxing exact fairness, Garg and Murhekar~\citeyearpar{garg-two-efx26} prove that a $2$-EFX
allocation always exists for general additive chores. For unequal
obligations, Garg, Murhekar, and Qin~\citeyearpar{garg-weighted-ef1po24} establish weighted EF1+PO for two chore types. Our result
achieves exact EFX together with PO for equal obligations and
arbitrary positive cost ratios, by restricting the number of types.

\paragraph{Chores: beyond additivity.}
Beyond additive chore costs, Lin, Liu, Tao, and Zhou~\citeyearpar{lin-binary-marginals26} show that EFX
can fail even for monotone functions with binary marginals, using
binary XOS and binary supermodular counterexamples with $18$ agents
and $53$ chores. 
Separately,
Chandramouleeswaran and Nimbhorkar~\citeyearpar{chandramouleeswaran-ef1po26} give a two-agent chore instance with
unweighted coverage costs that admits no EF1+PO allocation.

\paragraph{Goods.}
The general existence question for complete EFX allocations of
additive goods remains open. Chaudhury, Garg, and Mehlhorn~\citeyearpar{chaudhury-three-efx24} prove existence for three
agents, and Gorantla, Marwaha, and Velusamy~\citeyearpar{gorantla-item-types23} establish it for two item types.
Davidiuk et al.~\citeyearpar{davidiuk-two-goods26} strengthen this to EFX+PO for strictly positive
values and two types, and give the algorithm used in our mixed
construction. EF1+PO is guaranteed for general additive goods by
maximum Nash welfare, as shown by Caragiannis et al.~\citeyearpar{caragiannis-nash19}.
Amanatidis et al.~\citeyearpar{amanatidis-goods-survey23} provide a broader survey.

Recent impossibility results for \emph{nonadditive goods} concern
strictly larger valuation domains. Akrami et al.~\citeyearpar{akrami-no-efx26}
give a symmetric counterexample to EFX existence for three agents
and eight goods, with weighted coverage valuations, a subclass of
submodular valuations. Chandramouleeswaran and
Nimbhorkar~\citeyearpar{chandramouleeswaran-ef1po26} show that even EF1 can be incompatible with PO for
two agents with unweighted coverage valuations. 

\paragraph{Mixed goods and chores.}
Agents in mixed instances may disagree on item signs.
Liu et al.~\citeyearpar{liu-mixed-survey24} survey this setting.
We use the EFX formulation of Aziz et al.~\citeyearpar{aziz-goods-chores22}
and Aleksandrov and Walsh~\citeyearpar{aleksandrov-mixed20}, stated in
Definition~\ref{def:mixed-efx}. Our strict-sign model avoids
differences in conventions for zero-valued items.

EFX can fail even with additive utilities and common signs,
as shown by the lexicographic counterexample of
Hosseini et al.~\citeyearpar{hosseini-lexicographic23}.
Positive EFX+PO results cover absolute-identical utilities,
where each item's magnitude is the same across agents,
and the common value set $\{-\alpha,0,\beta\}$ with
$\alpha,\beta>0$~\citep{aleksandrov-mixed20}, as well as
restricted mixed goods with identical utilities for pure
bads~\citep{livanos-mixed22}.

Gafni et al.~\citeyearpar{gafni-copies23} relate mixed allocations to
allocations of copies through a goods--chores duality based on
envy without commons. Our related complement-count reduction
uses a capacity bound to map two-type goods allocations back
to feasible mixed allocations while preserving EFX and PO.
A direct construction handles the remaining instances.

\subsection{Use of AI}
The algorithmic idea underlying the main result establishing the existence of EFX+PO allocations for two types of chores was developed by the authors. GPT-6 Astra assisted in developing the full technical arguments, which were then examined in detail and simplified by the authors. For the mixed goods and chores theorem, the model proposed the complement-count reduction, which the authors likewise examined in detail and simplified. The same model was used for writing assistance, including drafting technical text, correcting typographical errors, and improving the organization of the manuscript. Claude Opus 5.5 was also used to assist with proof checking and manuscript review. All claims and proofs were verified by the authors.

\section{Preliminaries}\label{sec:preliminaries}

Let $N=[n]$ be the agents, and let $m_A,m_B$ count the chores
of types $A,B$, with $m=m_A+m_B$. Agent $i$ has additive costs,
with per-chore costs $\alpha_i,\beta_i>0$. Normalize by $\alpha_i$
and sort by $r_i=\beta_i/\alpha_i$, recording the permutation.
Both operations preserve EFX and PO and yield
\[
 c_i(A)=1,\qquad c_i(B)=r_i,\qquad 0<r_1\le\cdots\le r_n.
\]
A complete allocation consists of pairs $X_i=(a_i,b_i)$ of
nonnegative integers with $\sum_i a_i=m_A$ and $\sum_i b_i=m_B$.
Agent $i$ evaluates $X_j$ at cost $c_i(X_j)=a_j+r_ib_j$.


\begin{definition}[EFX]\label{def:efx}
An allocation $X$ is
\emph{envy-free up to any chore} if
\begin{equation}\label{eq:efx}
 c_i(X_i\setminus\{e\})\le c_i(X_j)
 \quad\text{for all }i,j\text{ and every chore }e\in X_i.
\end{equation}
\end{definition}
Deleting a cheapest own chore leaves the largest remaining cost,
so checking this deletion suffices. Empty bundles impose no condition.


\begin{definition}[PO]\label{def:po}
A complete allocation $Y$ \emph{Pareto-dominates} $X$ if
$c_i(Y_i)\le c_i(X_i)$ for every $i$, with at least one strict
inequality. An allocation is \emph{Pareto-optimal} if no
complete allocation Pareto-dominates it.
\end{definition}
Fractional Pareto optimality rules out improvements even when
chores can be split.


\begin{definition}\label{def:proper}
An allocation is \emph{threshold-proper} with pivot $t\in[n]$
if $a_i<r_i$ for $i<t$ and $r_jb_j<1$ for $j>t$.
There is no restriction at the pivot.
\end{definition}
Before the pivot, an agent's entire $A$ stock costs less than one
$B$ chore. After it, its entire $B$ stock costs less than one
$A$ chore. Both types may occur on either side.


With one agent, assigning all chores to it is EFX and PO.
With one chore type, bundle sizes differing by at most one give
EFX, and every complete allocation is PO. The empty instance is
trivial. We therefore assume $n\ge2$ and $m_A,m_B\ge1$.
Ratios may coincide.
For running-time bounds, the input gives the multiplicity of each
type and the output gives two counts per agent. As in the goods
algorithm, arithmetic, comparisons, and integer rounding take constant
time. Explicitly listing all $m$ individual chores would additionally
require $\Omega(m)$ time.

\paragraph{Goods and chores}


Outside Section~\ref{sec:mixed}, we use positive chore costs $c_i$
to simplify inequalities.
In the mixed setting of Section~\ref{sec:mixed}, agents maximize
additive valuations $v_i$. We consider only common signs.
All agents regard type $A$ as goods and type $B$ as chores,
so $v_i(A)>0$ and $v_i(B)<0$ for every $i$.

\begin{definition}[EFX for goods and chores]\label{def:mixed-efx}
Following~\citep{aziz-goods-chores22,aleksandrov-mixed20},
a complete allocation $X$ is EFX if, for every pair $i\ne j$,
\[
 v_i(X_i)\ge v_i(X_j\setminus\{g\})
 \quad\text{for every good }g\in X_j,
\]
and
\[
 v_i(X_i\setminus\{c\})\ge v_i(X_j)
 \quad\text{for every chore }c\in X_i.
\]
\end{definition}
Both conditions must hold, each deleting one item from the
original allocation, with no simultaneous deletion from both bundles.

%% file: 02_efficiency.tex
\section{Pareto Optimality of Threshold-Proper Allocations}\label{sec:efficiency}
Threshold-properness restricts the direction of any improving
exchange. Evaluating all changes at the pivot's ratio then gives
a contradiction to conservation of the two chore types.

\begin{proposition}\label{cor:proper-po}
Every threshold-proper allocation is PO.
\end{proposition}
\begin{proof}
Suppose $X$ is threshold-proper with pivot $t$ and admits a
Pareto improvement $Y$. Write
$\Delta a_i=a_i(Y)-a_i(X)$ and $\Delta b_i=b_i(Y)-b_i(X)$.
Weak improvement of agent $i$ means
\[
 \Delta a_i+r_i\Delta b_i\le0,
\]
with a strict inequality for at least one agent.

For $i<t$, receiving even one $B$ chore would increase its cost
by at least $r_i-a_i>0$, even if all its $A$ chores were removed.
Thus $\Delta b_i\le0$. For $i>t$, receiving one $A$ chore would
likewise increase its cost by at least $1-r_ib_i>0$ even after
removing all its $B$ chores. Hence $\Delta a_i\le0$.

The ratios $r_i$ differ, so $\sum_i r_i\Delta b_i$ need not
be zero even though $\sum_i\Delta b_i=0$.
We therefore put $\rho=r_t$ and evaluate every change with
the common coefficients $(1,\rho)$. We show that every weak
personal improvement is nonpositive under these coefficients,
and every strict personal improvement is strictly negative. If $i<t$, then $r_i\le\rho$ and $\Delta b_i\le0$, so
\[
 \Delta a_i+\rho\Delta b_i
 \le\Delta a_i+r_i\Delta b_i\le0.
\]
If $i>t$, then $r_i\ge\rho$ and $\Delta a_i\le0$. Therefore
\[
 \Delta a_i+\rho\Delta b_i
 =\frac{\rho}{r_i}(\Delta a_i+r_i\Delta b_i)
  +\left(1-\frac{\rho}{r_i}\right)\Delta a_i\le0.
\]
For $i=t$, the common-coefficient inequality is exactly the
agent's own weak improvement condition.
A strict decrease in any agent's own cost also makes its
common-coefficient expression strictly negative.
For $i>t$, this uses the positive factor $\rho/r_i$ multiplying
$\Delta a_i+r_i\Delta b_i$.

Summing over all agents would consequently give
\[
 \sum_i\Delta a_i+\rho\sum_i\Delta b_i<0.
\]
Both sums on the left are zero because $X$ and $Y$ allocate the
same numbers of chores. This contradiction proves PO.
\end{proof}

The proof uses integrality only when a positive change in a count
is at least one whole chore. It does not rule out improvements that
transfer fractions of chores. Indeed, EFX and fPO are incompatible
even for two types~\citep{aziz-two-chores23}.

%% file: 03_path.tex
\section{Water Filling and the Allocation Path}\label{sec:path}


Let $L=|\{i:r_i<1\}|$ and $H=n-L$. We first construct an allocation
under the orientation condition
\begin{equation}\label{eq:orientation}
 H\ge1,\qquad m_BH\ge m_AL.
\end{equation}
Section~\ref{sec:completion} shows that interchanging the two types
handles every instance in which this condition fails. In the chosen
orientation, we require $b_j=0$ after the pivot, so properness reduces
to $a_i<r_i$ before it.

We organize the candidate allocations into an ordered
\emph{allocation path}, with one \emph{pivot segment} for each
$t=t_0,\ldots,n$, where $t_0=L+1$ is the first index with $r_t\ge1$.
Section~\ref{sec:path-family} defines these segments, their starts and
endpoints, and the transitions between them. Algorithm~\ref{alg:chores}
uses two binary searches to locate a proper allocation on this path
that also satisfies EFX.

\subsection{Water Filling}\label{sec:water-filling}
Suppose the $B$ chores have already been allocated, with count vector
$b=(b_1,\ldots,b_n)$. We assign the $A$ chores using a common
coefficient $\rho\ge1$ for type $B$. Write
$a=(a_1,\ldots,a_n)$ for the vector of $A$ counts: $a$ denotes the
whole vector, whereas $a_i$ is the number assigned to agent $i$.
Initialize $a=\mathbf{0}\in\mathbb Z_{\ge0}^n$. Repeatedly give one
$A$ chore to an agent with minimum current load $a_i+\rho b_i$,
breaking ties in favor of the larger index. After $m_A$ assignments,
denote the resulting vector by $a=\WF_\rho(b)$.
The coefficient $\rho$ is used only to construct the allocation;
EFX must still be checked using each agent's own ratio $r_i$.

If $a_i>0$, immediately before agent $i$ received
its last $A$ chore, its load was $a_i-1+\rho b_i$. It was chosen
with minimum load at that step. Every other agent's load can only
increase afterwards, so for every $j$,
\begin{equation}\label{eq:wf}
 a_i-1+\rho b_i\le a_j+\rho b_j
 \qquad\text{whenever }a_i>0.
\end{equation}
To compare two runs of water filling, we represent their possible
assignments explicitly. A \emph{slot} $(i,q)$ is the assignment of
the $(q+1)$st $A$ chore to agent $i$, after it has already received
$q$ such chores. Its value is the load just before that assignment:
\[
 \val_{\rho,b}(i,q)=\rho b_i+q,\qquad q=0,1,2,\ldots.
\]
Order all slots by increasing value and, at equal values, by
decreasing agent index. Water filling selects the first $m_A$ slots
in this order. Indeed, at each step agent $i$'s first unused slot
$(i,a_i)$ has value $a_i+\rho b_i$, the load compared by the
allocation rule.

The rank of a slot is its position in this order, starting from
one. A slot is selected precisely when its rank is at most $m_A$.

\subsection{The Allocation Family and Its Transitions}\label{sec:path-family}

For a pivot $t\in\{t_0,\ldots,n\}$ with $t\ge2$, set
$k_t=\floor{m_B/t}$. For each integer $0\le k\le k_t$, construct
$W(t,k)$ by giving the pivot $k$ chores of type $B$ and balancing
the remaining $m_B-k$ over agents $1,\ldots,t-1$, with extra chores
assigned to smaller indices. Agents after the pivot receive no $B$
chores. Writing $m_B-k=q_B(t-1)+s$ with $0\le s<t-1$, we obtain
\begin{equation}\label{eq:path-b}
 b_i=\begin{cases}
 q_B+1,&1\le i\le s,\\
 q_B,&s<i<t,\\
 k,&i=t,\\
 0,&i>t.
 \end{cases}
\end{equation}
Water filling with $a=\WF_{r_t}(b)$ then allocates all $A$ chores.
If $t_0=1$, we also define $W(1,m_B)$ by giving all $B$ chores
to agent~1 and setting $a=\WF_{r_1}(b)$, and put $k_1=m_B$.

For $t\ge2$, the \emph{pivot segment} lists $W(t,k)$ in increasing
order of $k$, from $0$ to $k_t$. Its \emph{start} and \emph{endpoint} are
\[
 S_t=W(t,0),\qquad E_t=W(t,k_t).
\]
The segment at $t=1$, when present, consists only of
$S_1=E_1=W(1,m_B)$. The \emph{allocation path} concatenates these
segments in increasing pivot order, from $t_0$ to $n$.
Its \emph{starting point} is $S_{t_0}$ and its \emph{final endpoint}
is $E_n=W(n,k_n)$. These are indexed candidates, so distinct
positions on the path may represent the same allocation.

We call $W(t,k)$ \emph{proper} if $a_i<r_i$ for every $i<t$.
Since $b_j=0$ for $j>t$, this is precisely threshold-properness
with pivot $t$, and Proposition~\ref{cor:proper-po} gives PO.
The $B$ counts before the pivot are nonincreasing and differ by at
most one. Each is at least $b_t=k$, because
$m_B-k\ge(t-1)k$.

\paragraph{Moving within a pivot segment}
For $t\ge2$ and $k<k_t$, the transition from $W(t,k)$ to $W(t,k+1)$
transfers one $B$ chore to the pivot. The donor is the agent with
\emph{index} $\delta=s$ if $s>0$ and $\delta=t-1$ otherwise,
using the remainder $s$ in~\eqref{eq:path-b}. Write $d=b_\delta$
for its old $B$ count. The transfer changes this count to $d-1$
and the pivot's to $k+1$, leaving all other $B$ counts unchanged.
Every new count before the pivot is $d$ or $d-1$. The transfer
is feasible because $m_B\ge t(k+1)$ implies $d\ge k+1$.
We then recompute $a=\WF_{r_t}(b)$ with the same coefficient
$r_t$, which may change several agents' $A$ counts.

\paragraph{Moving to the next pivot}
For $t<n$, the segment endpoint $E_t$ balances all $B$ chores
over $[t]$, with extras at smaller indices. This is exactly the
$B$ vector of the next segment's start $S_{t+1}=W(t+1,0)$.
The transition therefore keeps $b$ fixed and recomputes $a$
with coefficient $r_{t+1}$ in place of $r_t$.
The same rule covers the singleton segment at $t=1$.

\subsection{EFX for Agents Holding Type A}
Water filling already settles many of the EFX comparisons. In a
proper allocation on the path, every agent holding an $A$ chore
satisfies EFX. The following slightly more general formulation
will also be useful at segment endpoints.

\begin{lemma}\label{lem:a-holders}
Let $X$ be threshold-proper with pivot $t$, where $r_t\ge1$.
Suppose $b_j=0$ for $j>t$ and $a=\WF_{r_t}(b)$.
Then every agent $i$ with $a_i>0$ satisfies all its EFX inequalities.
\end{lemma}
\ifdefined\ExpandedTreatment
\begin{proof}
Put $\rho=r_t$, fix an agent $i$ with $a_i>0$, and consider any
target $j$.

If $i<t$, properness gives $0<a_i<r_i$. Since $a_i$ is an
integer, $r_i>1$, so $A$ is a cheapest chore in its bundle.
If $b_j\le b_i$, then
\begin{align*}
 a_i-1+r_ib_i-a_j-r_ib_j
 &=a_i-1+\rho b_i-a_j-\rho b_j\\
 &\quad-(\rho-r_i)(b_i-b_j)\le0.
\end{align*}
Here the first line is nonpositive by~\eqref{eq:wf}, and the
subtracted term is nonnegative. If $b_j>b_i$, integrality gives
$b_j\ge b_i+1$, and the threshold bound yields
\[
 a_i-1+r_ib_i<r_i(b_i+1)\le r_ib_j\le a_j+r_ib_j.
\]
Thus deleting a cheapest own chore removes envy in both cases.

For $i=t$, a cheapest own chore is again $A$ and $r_i=\rho$,
so the desired comparison is exactly~\eqref{eq:wf}.

For $i>t$, its bundle contains only $A$ chores, and $r_i\ge\rho$.
Consequently
\[
 a_i-1\le a_j+\rho b_j\le a_j+r_ib_j.
\]
This proves the assertion for all positions of $i$.
\end{proof}
\else
\begin{proof}
Put $\rho=r_t$, fix an agent $i$ with $a_i>0$, and consider any
target $j$.

If $i<t$, properness gives $0<a_i<r_i$. Since $a_i$ is an
integer, $r_i>1$, so $A$ is a cheapest chore in its bundle.
If $b_j\le b_i$, then
\begin{align*}
 a_i-1+r_ib_i-a_j-r_ib_j
 &=a_i-1+\rho b_i-a_j-\rho b_j\\
 &\quad-(\rho-r_i)(b_i-b_j)\le0.
\end{align*}
Here the first line is nonpositive by~\eqref{eq:wf}, and the
subtracted term is nonnegative. If $b_j>b_i$, integrality gives
$b_j\ge b_i+1$, and the threshold bound yields
\[
 a_i-1+r_ib_i<r_i(b_i+1)\le r_ib_j\le a_j+r_ib_j.
\]
Thus deleting a cheapest own chore removes envy in both cases.

For $i=t$, a cheapest own chore is again $A$ and $r_i=\rho$,
so the desired comparison is exactly~\eqref{eq:wf}.

For $i>t$, its bundle contains only $A$ chores, and $r_i\ge\rho$.
Consequently
\[
 a_i-1\le a_j+\rho b_j\le a_j+r_ib_j.
\]
This proves the assertion for all positions of $i$.
\end{proof}
\fi

To prove that a proper path allocation is EFX, it remains to
check agents holding only $B$ chores. Indeed,
Lemma~\ref{lem:a-holders} covers all agents holding an $A$ chore,
and agents with empty bundles have no chore to delete.

For a $B$-only agent $i\le t$, deleting any own chore leaves
cost $r_i(b_i-1)$. Its EFX comparison with agent $j$ holds
whenever $b_j\ge b_i-1$, since
\[
 r_i(b_i-1)\le r_ib_j\le a_j+r_ib_j.
\]
Every target $j<t$ satisfies this condition: the $B$ counts
before the pivot differ by at most one, and the pivot's
$B$ count is no larger than any of these counts.
Therefore, the only remaining EFX comparisons are those with
\begin{equation}\label{eq:unsafe}
 i\le t,\quad a_i=0<b_i,\quad j\ge t,\quad b_j\le b_i-2.
\end{equation}

\subsection{Auxiliary Lemmas for the Search}





\ifdefined\ExpandedTreatment
The proofs of the three lemmas below appear, in order, in
Sections~\ref{sec:initial-proof}, \ref{sec:crossing}, and
\ref{sec:completion}.
\else
The proofs of these lemmas are given in Section~\ref{sec:initial-proof}, Section~\ref{sec:crossing-proof}, and Section~\ref{sec:completion}, respectively.
\fi

\begin{lemma}\label{lem:start}
Under $H\ge1, m_BH\ge m_AL$, $S_{t_0}$ is proper.
\end{lemma}

\begin{lemma}\label{lem:crossing}
Let $t\ge2$, $\rho=r_t\ge1$, and $0\le k<\floor{m_B/t}$.
If $X=W(t,k)$ is proper and $X^+=W(t,k+1)$ is not proper, then
$X$ is EFX.
\end{lemma}
\ifdefined\ExpandedTreatment\else
The proof compares the slot orders of $X$ and $X^+$.
An agent violating properness in $X^+$ yields a lower bound
on every old bundle's load at the common coefficient $\rho$.
Balanced $B$ counts then turn this bound into EFX comparisons
at each agent's own ratio.
\fi

\begin{lemma}\label{lem:boundary}
Let $X=W(t,\floor{m_B/t})$ be proper, where $r_t\ge1$.
If $a_t\ge r_t$, then $X$ is EFX. If $a_t<r_t$ and $t<n$,
then $W(t+1,0)$ is proper. The proper endpoint with $t=n$
is always EFX, regardless of the value of $a_n$.
\end{lemma}

\ifdefined\ExpandedTreatment
\subsection{The Algorithm and the Main Theorem}
\else
\section{EFX and PO for Two Types of Chores}\label{sec:chore-algorithm}
\fi

The crossing lemma certifies a proper allocation just before an
internal loss of properness, while the endpoint lemma handles
transitions between pivot segments and the final endpoint $E_n$.
The algorithm first searches the segment starts $S_t$ and then
searches within one segment. Each binary search maintains an
interval of indices whose lower bound represents a proper allocation
and whose upper bound represents an improper one, without assuming
monotonicity of properness.

The algorithm is stated for the normalized, sorted instance satisfying
\eqref{eq:orientation}. If necessary, interchange the types and
reverse the agent order as described in Section~\ref{sec:completion}.
After running the algorithm, undo these changes of coordinates
and the initial sorting permutation.

\begin{theorem}
\label{thm:main}
Every instance with two types of indivisible chores and
strictly positive additive costs admits a complete EFX and
Pareto-optimal allocation. For $n\ge2$ and $m_A,m_B\ge1$,
Algorithm~\ref{alg:chores}, together with the preprocessing above,
finds one in $O(n\log n+\log m)$ time. The remaining cases are
handled as described in Section~\ref{sec:preliminaries}.
\end{theorem}

\begin{algorithm}[tbp]
\caption{EFX and PO allocation in the chosen orientation}\label{alg:chores}
\begin{algorithmic}[1]
\Require Sorted ratios $0<r_1\le\cdots\le r_n$, $n\ge2$,
$m_A,m_B\ge1$, $H\ge1$, $m_BH\ge m_AL$.
\If{$S_n$ is proper}
 \State $t\gets n$.
\Else
 \State $\ell\gets L+1$; $u\gets n$.
 \While{$u-\ell>1$}
  \State $h\gets\floor{(\ell+u)/2}$; $Y\gets S_h$.
  \State \textbf{if} $Y$ is proper \textbf{then} $\ell\gets h$ \textbf{else} $u\gets h$.
 \EndWhile
 \State $t\gets\ell$.
\EndIf
\State $X\gets E_t$.
\State \textbf{if} $X$ is proper \textbf{then return} $X$.
\State $\ell\gets0$; $u\gets k_t$; $X\gets S_t$.
\While{$u-\ell>1$}
 \State $h\gets\floor{(\ell+u)/2}$; $Y\gets W(t,h)$.
 \State \textbf{if} $Y$ is proper \textbf{then} $(\ell,X)\gets(h,Y)$.
 \State \textbf{else} $u\gets h$.
\EndWhile
\State \Return $X$.
\end{algorithmic}
\end{algorithm}
The first search uses $\ell,u$ as pivot indices; the second uses
them as numbers of $B$ chores at the chosen pivot. During the
second search, $X=W(t,\ell)$ is the retained proper allocation,
and $Y$ is the candidate being tested.

\begin{proof}

Lemma~\ref{lem:start} makes the path's starting point $S_{t_0}$
proper. If $S_n$ is improper, the first search maintains indices
$\ell<u$ with $S_\ell$ proper and $S_u$ improper.
It stops when $u=\ell+1$, giving a proper $S_t$ and an improper
$S_{t+1}$ for $t=\ell$. If $S_n$ is proper, the algorithm
instead chooses the final pivot $t=n$.

Suppose $E_t$ is proper. For $t=n$, the final-endpoint assertion of
Lemma~\ref{lem:boundary} gives EFX. For $t<n$, the same lemma says
that $a_t(E_t)<r_t$ would make $S_{t+1}$ proper, contrary to the
search invariant. Hence $a_t(E_t)\ge r_t$, and its other assertion
gives EFX. Thus returning a proper $E_t$ is valid in both cases.

If $E_t$ is improper, its proper start is distinct from it, so
$t\ge2$ and $k_t>0$. The second search finishes at a proper
$W(t,\ell)$ followed by an improper $W(t,\ell+1)$.
Lemma~\ref{lem:crossing} gives EFX of the returned allocation.
Both searches terminate because each step halves an integer
interval. Every output is complete and proper, so
Proposition~\ref{cor:proper-po} supplies PO.

\ifdefined\ExpandedTreatment
If the types were interchanged, transformed costs equal original
costs divided by $r_i>0$, also after deletions. Undoing this
transformation and the agent permutation therefore preserves EFX
and PO, completing the existence proof.

There are $O(\log n+\log m)$ allocation queries.
Section~\ref{sec:implementation} implements each in $O(1)$ time
using at most eight intervals of identical bundles. Preprocessing
takes $O(n\log n)$ time, and expanding the final allocation
takes $O(n)$, giving the stated bound.
\else
Section~\ref{sec:completion} shows that one orientation satisfies
\eqref{eq:orientation} and that returning to the input coordinates
preserves EFX and PO.

\par\noindent\emph{Running time}.\quad\phantomsection\label{sec:implementation}
The searches make $O(\log n+\log m)$ queries. Each
query takes $O(1)$ time without constructing all $n$ bundles
or running $m_A$ greedy steps, as follows.

The $B$ counts in \eqref{eq:path-b} form at most four intervals:
two balanced prefix groups, the pivot, and the suffix. Their
endpoints and base loads $r_tb_i$ determine the water-filling
level. Round down the $A$ counts and assign the remainder in
next-slot order. Ties give extra chores to a suffix of each
group, producing at most eight intervals of identical bundles.

Properness requires only $a_v<r_v$ at the first index $v$ of each
strict-prefix interval, since ratios are sorted. The suffix has
no $B$ chores. The level and rounding rule, and its constant-time
implementation, are justified in Section~\ref{sec:water-details}.

Normalizing and sorting take $O(n\log n)$ time; selecting
the orientation and restoring the final labels take $O(n)$.
Expanding the final interval description into $2n$ counts also
takes $O(n)$. Thus the total running time is $O(n\log n+\log m)$.
\fi
\end{proof}

\subsection{Computing Water Filling in Constant Time}\label{sec:water-details}
We count arithmetic operations, comparisons, and integer
rounding as constant-time steps.

\paragraph{The level and rounding rule}
Fix $\rho\ge1$ and the $B$ counts $b_1,\ldots,b_n$. Put
$h_i=\rho b_i$. If $m_A=0$, return the zero vector. Otherwise,
find the level $h$ satisfying
\begin{equation}\label{eq:water-level}
 \sum_{i=1}^n\max\{0,h-h_i\}=m_A.
\end{equation}
This is the level obtained by allowing the $A$ chores to be divided.
We use it only to compute the integral allocation.

Now set
\begin{equation}\label{eq:water-rounding}
 d_i=\floor{\max\{0,h-h_i\}},\qquad
 R=m_A-\sum_i d_i.
\end{equation}
Start with $a_i=d_i$ and increment the counts of the first $R$
agents ordered by $(h_i+d_i,-i)$. We first prove that this rule
gives exactly $\WF_\rho(b)$; then we implement it without listing
the individual agents or sorting $n$ slots.

Let $I=\{i:h_i<h\}$. By~\eqref{eq:water-level},
\[
 R=\sum_{i\in I}(h-h_i-d_i),\qquad 0\le R<|I|\le n.
\]
Every slot already selected by the counts $d_i$ has value at most
$h-1$. Every unselected slot has value strictly greater than $h-1$:
for $i\in I$, the first such value is
$h_i+d_i=h-\{h-h_i\}>h-1$, where $\{x\}=x-\floor{x}$;
for $i\notin I$, it is $h_i\ge h$.
Hence all the initially selected slots precede all unselected ones.

For every $i\in I$, the next slot has value at most $h$.
There are more than $R$ such agents. On the other hand, the
\emph{second} unselected slot of every agent has value greater
than $h$. Therefore the next $R$ slots in the full order belong
to distinct agents and are exactly the $R$ smallest first-unselected
slots. The stated order selects these slots with the prescribed
index rule. If $R=0$, no additional slot is needed.
Thus the procedure returns the same allocation as assigning the
$A$ chores one by one.

\paragraph{Constant-size representation}
For $W(t,k)$ with $t\ge2$, the $B$ counts are constant on the
nonempty intervals among
\[
 [1,s],\quad[s+1,t-1],\quad\{t\},\quad[t+1,n],
\]
where $s$ is defined in~\eqref{eq:path-b}. At $t=1$ there are
at most two such intervals. Call these groups $g=1,\ldots,p$,
where $p\le4$. Each is described by its left and right indices,
its length $N_g$, and its common base load $\eta_g=r_tb_i$.
All these data follow from $(t,k)$ in constant time.

Sort the at most four groups by increasing $\eta_g$.
For the first $j$ groups let
\[
 M_j=\sum_{g=1}^j N_g,\qquad
 H_j=\sum_{g=1}^j N_g\eta_g,\qquad
 h^{(j)}=\frac{m_A+H_j}{M_j}.
\]
Choose the first $j$ for which $j=p$ or
$h^{(j)}\le\eta_{j+1}$, and set $h=h^{(j)}$.
For $j=1$, positivity of $m_A$ gives $h^{(1)}>\eta_1$.
For $j>1$, the preceding failed test gives
$m_A+H_{j-1}>M_{j-1}\eta_j$; adding $N_j\eta_j$ proves
$h^{(j)}>\eta_j$. All included bases are therefore below $h$,
and all excluded bases are at least $h$. Thus
\[
 \sum_{g=1}^p N_g\max\{0,h-\eta_g\}=m_A,
\]
which is exactly~\eqref{eq:water-level}. Equal base loads cause
no ambiguity, and the entire calculation takes constant time.

Within group $g$, the rounded count is
$d_g=\floor{\max\{0,h-\eta_g\}}$. Compute
$R=m_A-\sum_gN_gd_g$ and order the groups by their next-slot
values $\eta_g+d_g$. For equal values, put the group with larger
indices first. Distinct groups are disjoint index intervals, so
this orders every tie consistently with the water-filling rule.
Process the groups in this order: in a group of length $N_g$,
give one extra $A$ chore to its last $\min\{R,N_g\}$ agents,
and reduce $R$ by that number. The rounding argument above shows
that no agent needs a second extra chore.

Each original group consequently splits into at most two intervals,
with counts $d_g$ and $d_g+1$. The allocation is represented by at
most eight contiguous intervals carrying identical pairs $(a_i,b_i)$.
Sorting and processing a constant number of groups takes $O(1)$
time, including reconstructing their index order.

To test properness, intersect these intervals with $[1,t-1]$.
On a nonempty resulting interval with first index $v$ and common
$A$ count $a$, the condition for all its agents is equivalent to
$a<r_v$, since the ratios are nondecreasing. There are at most
eight tests. The suffix condition holds automatically because
$b_i=0$ for $i>t$. Thus a query and its properness test both take
$O(1)$ time. This bound uses the special form of $W(t,k)$, not
an arbitrary vector of $B$ counts.

%% file: 04_crossing_and_completion.tex
\newcommand{\CrossingExample}{%
\paragraph{A numerical crossing and its injection}
Take $r=(1/3,1,3/2)$, $m_A=3$, and $m_B=5$. The adjacent allocations
at pivot $t=3$ are
\[
\begin{array}{c|c|c}
 & a & b\\\hline
 W(3,0)&(0,0,3)&(3,2,0)\\
 W(3,1)&(0,1,2)&(2,2,1).
\end{array}
\]
The old allocation is proper; the new one fails at $p=2$, since
$a_2^+=1=r_2$. The donor is instead $\delta=1$. In the notation
of the proof, $c=1$, $\kappa=0$, $F=3$, and $z=5/2$, and
\[
 S^-=\{(3,0),(3,1),(3,2)\},\quad
 T^+=\{(3,0),(3,1),(2,0)\}.
\]
The first two names map to themselves. The exceptional slot $(3,2)$
has old value 2 but new value $7/2>F$; map it to the critical reserve
$(2,0)$, whose new value is $F=3$. The reserve's old value is also 3,
so it is not in $S^-$ and no collision occurs. The new values of
$(3,0),(3,1),(2,0)$ are $3/2,5/2,3$, respectively. At height 3,
$(2,0)$ precedes $(1,0)$ by the larger-index rule. The algorithm returns
the old allocation; its residual costs are $(2/3,1,2)$, and direct comparison
confirms EFX. Losing properness does not itself imply losing EFX.
}
\newcommand{\InitialChoreProof}{%
\ifdefined\ExpandedTreatment
\begin{proof}[Proof of Lemma~\ref{lem:start}]
If $L=0$, the initial allocation is $W(1,m_B)$. There is no agent
with index below the pivot, so properness is vacuous.

Suppose $L>0$. Since $H\ge1$, the pivot $L+1$ exists and
$\rho=r_{L+1}\ge1$. Write
\[
 m_B=Lq_B+s,\qquad 0\le s<L.
\]
In $W(L+1,0)$ the first $L$ agents have $q_B$ or $q_B+1$ chores
of type $B$, whereas the remaining $H$ agents have none.
The first slot of any agent $i\le L$ has value at least $\rho q_B$.
Each of the $H$ agents $j>L$ has $q_B+1$ slots of values
$0,1,\ldots,q_B$. These values are at most $q_B\le\rho q_B$.
If equality occurs, $j>i$ makes the slot of $j$ precede the
first slot of $i$. Consequently at least $H(q_B+1)$ slots
precede any first slot of an agent in $[L]$.

Condition~\eqref{eq:orientation} gives
\[
 m_A\le Hm_B/L=H(q_B+s/L)<H(q_B+1).
\]
None of the first $m_A$ selected slots belongs to an agent
$i\le L$. Hence every such agent has $a_i=0<r_i$, exactly
the properness condition for pivot $L+1$. This argument also
covers $q_B=0$; ties at value zero are resolved in the required
direction by the same index rule.
\end{proof}
\else
\begin{repeatedlemma}{lem:start}
Under $H\ge1, m_BH\ge m_AL$, $S_{t_0}$ is proper.
\end{repeatedlemma}
\begin{proof}
If $L=0$, the start $W(1,m_B)$ is proper by definition.
For $L>0$, put $\rho=r_{L+1}\ge1$ and write
$m_B=Lq_B+s$, $0\le s<L$. The first $L$ agents have at least
$q_B$ chores of type $B$, and the other $H$ agents have none.
Each latter agent has $q_B+1$ slots of values $0,\ldots,q_B$,
all preceding the first slot of any agent in $[L]$:
their values are at most $\rho q_B$, with ties resolved in
favor of the larger index. Moreover, \eqref{eq:orientation} gives
\[
 m_A\le Hm_B/L=H(q_B+s/L)<H(q_B+1).
\]
Thus none of the first $m_A$ slots belongs to $[L]$.
Every $i\le L$ receives $a_i=0<r_i$, proving properness.
\end{proof}
\fi
}

\ifdefined\ExpandedTreatment
\section{The Crossing Lemma}\label{sec:crossing}
\else
\section{Proofs for the Chore Construction}\label{sec:chore-proofs}
We prove initial properness and the crossing and endpoint lemmas,
and show that one of the two type orders satisfies the preprocessing condition.

\subsection{The Initial Allocation}\label{sec:initial-proof}
\InitialChoreProof
\Needspace{12\baselineskip}
\subsection{The Crossing Lemma}\label{sec:crossing-proof}
\begin{repeatedlemma}{lem:crossing}
Let $t\ge2$, $\rho=r_t\ge1$, and $0\le k<\floor{m_B/t}$.
If $X=W(t,k)$ is proper and $X^+=W(t,k+1)$ is not proper, then
$X$ is EFX.
\end{repeatedlemma}
\begin{proof}
Write $X_i=(a_i,b_i)$ and $X_i^+=(a_i^+,b_i^+)$ for the old
and new counts, and put $\rho=r_t$. The $A$ counts are recomputed
in the new allocation. Write $m_B-k=q_B(t-1)+s$, where
$0\le s<t-1$. The donor is $\delta=s$ if $s>0$, and
$\delta=t-1$ otherwise. For the $B$ counts, this donor, with
old count $d=b_\delta$, loses one chore and the pivot gains it:
\[
 b_\delta=d,\quad b_\delta^+=d-1,\qquad
 b_t=k,\quad b_t^+=k+1.
\]
Every new strict-prefix count is $d$ or $d-1$. Thus only two
slot lists change: the donor's values decrease by $\rho$ and
the pivot's increase by $\rho$.

\par\noindent\emph{The critical slot and the required bound}.\quad
Since $X^+$ is improper, some $p<t$ has $a_p^+\ge r_p$.
This critical agent need not be the donor. Define
\begin{equation}\label{eq:app-crossing-critical}
 c=\ceil{r_p},\quad \kappa=c-1,\quad
 F=\rho b_p^++\kappa,\quad z=F-(\rho-r_p).
\end{equation}
The slot $(p,\kappa)$ assigns the $c$th $A$ chore to $p$:
it is unselected in $X$ and selected in $X^+$.
Its new value is $F$, and $0\le\kappa<r_p\le\rho$.
We will prove that every old load $a_j+\rho b_j$ is at least $z$.
This load is the value of agent $j$'s first unselected old slot
$(j,a_j)$.

\begin{claim}\label{claim:app-crossing-rank}
For every $j$,
\begin{equation}\label{eq:app-crossing-bound}
 a_j+\rho b_j\ge z.
\end{equation}
\end{claim}
Let $S^-$ contain the old slots of numerical value strictly below
$z$. Let $T^+$ be the prefix of the new order through
$(p,\kappa)$, including this slot and respecting the tie rule.
As the critical slot is selected, $|T^+|\le m_A$.
An injection $S^-\to T^+$ will prove $|S^-|\le m_A$.

Every nonpivot slot in $S^-$ can keep its name: its value either
stays unchanged or decreases, so its new value is below $z\le F$.
A pivot slot can also keep its name if its new value is at most
$F$: at equality, $t>p$ places it before the critical slot.
The remaining pivot indices satisfy
\begin{equation}\label{eq:app-crossing-exceptional}
 F-\rho(k+1)<q<z-\rho k.
\end{equation}
This open interval has length $r_p$ and contains at most
$\ceil{r_p}=c$ integers. We find $c$ distinct unused images for
these slots. Since $b_p^+\in\{d,d-1\}$, there are two cases.

If $b_p^+=d$, reserve the donor slots
$(\delta,\kappa),\ldots,(\delta,\kappa+c-1)$. For their indices,
$q-\kappa\le c-1<r_p\le\rho$, so their new values satisfy
\[
 \rho(d-1)+q<\rho d+\kappa=F.
\]
Their old values are at least $F\ge z$. Hence these slots belong
to $T^+$, and none of their names was used by the same-name map.

If $b_p^+=d-1$, reserve
\[
 (\delta,0),\ldots,(\delta,\kappa-1),\quad(p,\kappa).
\]
The donor list is empty when $\kappa=0$. Its new values are
strictly below $F=\rho(d-1)+\kappa$, and the critical slot
belongs to $T^+$ by definition. Each reserved donor's old value
exceeds $z$, since
\[
 \rho d+q-z=2\rho+q-\kappa-r_p>0.
\]
Here $\kappa<r_p\le\rho$. The critical slot's old value is $F$
if $p\ne\delta$ and $F+\rho$ otherwise, so it too is at least
$z$. These $c$ images are distinct even if $p=\delta$, because
all reserved donor indices are below $\kappa$. They are unused
by the same-name map.

Map the exceptional slots to distinct reserved images. This
completes the injection and proves $|S^-|\le m_A$. If an old
first unselected slot had value below $z$, it and all $m_A$
selected slots would lie in $S^-$, a contradiction. This proves
Claim~\ref{claim:app-crossing-rank}.

\par\noindent\emph{From the common bound to EFX}.\quad
By Lemma~\ref{lem:a-holders}, every agent holding an
$A$ chore satisfies EFX. Empty bundles impose no condition.
Any remaining agent $i$ holds only $B$ chores, so
$i\le t$ and $a_i=0<b_i$.

A target $j$ with $b_j\ge b_i-1$ is safe, since
$r_i(b_i-1)\le r_i b_j\le a_j+r_i b_j$.
This includes every target $j<t$: the strict-prefix counts
differ by at most one, and each is at least the pivot count
$b_t=k$. Therefore it remains to consider a target $j\ge t$
with $b_j\le b_i-2$. Write $\omega=b_i-1-b_j\ge1$.
The balanced counts satisfy
\begin{equation}\label{eq:app-crossing-prefix}
 b_p^+\ge
 \begin{cases}b_i-1,&p\ge i,\\ b_i,&p<i.\end{cases}
\end{equation}
For $i<t$, $i\ne\delta$, these inequalities follow from the
nonincreasing, balanced new prefix and $b_i^+=b_i$.
For $i=\delta$, every new prefix count is at least $d-1$,
and every agent before the donor keeps count $d=b_i$.
For $i=t$, necessarily $p<i$; as $k<\floor{m_B/t}$,
the new prefix balances at least $(t-1)(k+1)$ chores and
each count is at least $k+1>b_i$.

Using \eqref{eq:app-crossing-bound}, subtract the residual cost of $i$:
\begin{align*}
 a_j+r_ib_j-r_i(b_i-1)
 &\ge \rho b_p^++\kappa-\rho+r_p\\
 &\quad-(\rho-r_i)b_j-r_i(b_i-1).
\end{align*}
If $p\ge i$, substituting $b_p^+\ge b_i-1$ makes this at least
\[
 (\rho-r_i)(\omega-1)+\kappa+r_p-r_i\ge0,
\]
because $\rho\ge r_i$, $\omega\ge1$, and $r_p\ge r_i$.
If $p<i$, substituting $b_p^+\ge b_i$ instead gives
\[
 (\rho-r_i)\omega+\kappa+r_p\ge0.
\]
Thus every remaining EFX inequality holds.
\end{proof}
\fi
\ifdefined\ExpandedTreatment
Suppose that $X=W(t,k)$ is proper but the next allocation
$X^+=W(t,k+1)$ is not. By Lemma~\ref{lem:a-holders}, only
comparisons from $B$-only agents remain. An agent whose $A$ count
violates properness in $X^+$ gives a lower bound on the old loads
at the common coefficient $\rho=r_t$. Balanced $B$ counts then
convert this bound into EFX at each agent's own ratio $r_i$.
\begin{proof}[Proof of Lemma~\ref{lem:crossing}]
For each agent $i$, write $X_i=(a_i,b_i)$ and
$X_i^+=(a_i^+,b_i^+)$. Thus $a=(a_1,\ldots,a_n)$ and
$b=(b_1,\ldots,b_n)$ are the old count vectors, and $a^+,b^+$
are the corresponding vectors in the proposed next allocation.
The superscript $+$ identifies this second allocation; it does not
mean that every count increases by one. In particular, all $A$
counts are recomputed by water filling.
The parameter $\rho$ is the same in both allocations. If $\delta<t$
is the donor and $d=b_\delta$, the changed $B$ counts are
\[
 b_\delta=d,\quad b_\delta^+=d-1,
 \qquad b_t=k,\quad b_t^+=k+1.
\]
Every new strict-prefix count is $d$ or $d-1$. In slot terms,
the donor's entire list moves down by $\rho$ and the pivot's list
moves up by $\rho$. All other slot values remain unchanged.

The donor $\delta$ is fixed by $B$-balancing. The critical agent
$p<t$, introduced below, violates its $A$-threshold after water
filling is recomputed and may differ from the donor.

\begin{table}[t]
\caption{Local notation for the crossing proof.}
\label{tab:crossing-notation}
\centering
\begin{tabular}{@{}l>{\raggedright\arraybackslash}p{.69\columnwidth}@{}}
\toprule
Symbol & Meaning\\
\midrule
$a,b$; $a^+,b^+$ & Counts in the old and proposed new allocations\\
$\rho=r_t$ & Common water-filling parameter in both allocations\\
$\delta,d$ & Donor and its old $B$ count\\
$p<t$ & Agent violating properness in the new allocation\\
$c,\kappa$ & $c=\ceil{r_p}$ and critical index $\kappa=c-1$\\
$F$ & New value of the critical slot $(p,\kappa)$\\
$z$ & $F-(\rho-r_p)$, the lower bound sought for every old load\\
$S^-,T^+$ & Source and target of the slot injection\\
\bottomrule
\end{tabular}
\end{table}

\par\noindent\emph{The critical slot}.\quad
Improperness of $X^+$ gives $p<t$ with $a_p^+\ge r_p$. Set
\begin{equation}\label{eq:critical}
 \begin{aligned}
 c&=\ceil{r_p},\qquad \kappa=c-1,\\
 F&=\rho b_p^++\kappa,\qquad z=F-(\rho-r_p).
 \end{aligned}
\end{equation}
The integer $c$ is the smallest $A$ count that violates
$a_p<r_p$. Since slot indices start at zero, the assignment of
this $c$th chore is the slot $(p,c-1)=(p,\kappa)$.
The positive number $r_p$ gives $c\ge1$, $\kappa\ge0$, and
$\kappa<r_p\le\rho$. In $X$, properness implies
$a_p\le c-1$, so this assignment has not been selected.
In $X^+$, the inequality $a_p^+\ge r_p$ implies $a_p^+\ge c$,
so it has been selected. Its new numerical value is $F$.

Our aim is to prove $a_j+\rho b_j\ge z$ for every old bundle.
The left side is also the value of agent $j$'s first unselected
old slot $(j,a_j)$. Thus we can prove the desired lower bound
by counting old slots below $z$. The number $z\le F$ is chosen
for this proof; it is not a cutoff computed by the algorithm,
nor need it equal the smallest old bundle load.

The shift from $F$ to $z$ makes the interval of exceptional pivot
indices have length $r_p$, so at most $c$ reserve slots are needed.
It also retains $r_p$ in the lower bound used for the individual
EFX comparisons. We first establish this bound.

\begin{claim}[Old first-unselected slots]\label{claim:slot-rank}
Every old first unselected slot satisfies
\begin{equation}\label{eq:rank-bound}
 a_j+\rho b_j\ge z\qquad(j\in N).
\end{equation}
\end{claim}
\par\noindent\emph{The source and target sets}.\quad
Let $S^-$ be the set of all old slots with numerical value
strictly below $z$. We do not yet know that these slots were selected.
Let $T^+$ be the prefix of the new full order ending at
$(p,\kappa)$, including that critical slot. This second definition
uses the tie-breaking rule as well as numerical values: a slot
tied with $(p,\kappa)$ belongs to the prefix only if it precedes
the critical slot or is that slot itself.

The critical slot is selected in $X^+$, so every slot in this
new prefix is selected. The prefix can contain fewer than $m_A$
slots, but cannot contain more:
\begin{equation}\label{eq:target-size}
 |T^+|=\rank^+(p,\kappa)\le m_A.
\end{equation}
We will assign a different slot in $T^+$ to each slot in $S^-$.
This proves $|S^-|\le |T^+|\le m_A$. The assignment is only a
counting argument; it does not move any chores between agents.
Most old slots can be matched to the new slot with the same pair
$(i,q)$. For the remaining slots, all belonging to the pivot,
we construct enough unused images.

\par\noindent\emph{Nonpivot slots}.\quad
If $(i,q)\in S^-$ and $i\ne t,\delta$, its new value equals
its old value, which is below $z\le F$. It strictly precedes
the critical slot and lies in $T^+$. If $i=\delta$, its new
value is its old value minus $\rho$, hence is below
$z-\rho<F$. It also lies in $T^+$. Distinct old names give
distinct new names, so this part of the map is injective.

\par\noindent\emph{Exceptional pivot slots}.\quad
For a pivot slot $(t,q)\in S^-$, its new value is its old value
plus $\rho$. If its new value is below $F$, keep its name.
If its new value equals $F$, also keep its name: $t>p$, so
the tie rule places $(t,q)$ before $(p,\kappa)$. These images belong
to $T^+$ and are distinct from all nonpivot images.

Only pivot slots with old value below $z$ and new value above
$F$ remain. Their indices satisfy
\begin{equation}\label{eq:exceptional-interval}
 F-\rho(k+1)<q<z-\rho k.
\end{equation}
The interval's length is
\[
 (z-\rho k)-(F-\rho(k+1))=z-F+\rho=r_p.
\]
An open interval of length $r_p$ contains at most $\ceil{r_p}=c$
integers. Indeed, if it contains $s$ integers, the first and last
differ by at least $s-1$ and by less than $r_p$, so $s<r_p+1$,
which implies $s\le\ceil{r_p}$. Restricting to $q\ge0$ cannot
increase the count. There are thus
at most $c$ exceptional slots.

To handle the exceptional slots, we reserve $c$ distinct images
in $T^+$. Their values in the old order are at least $z$, making these images
disjoint from the same-name part of the map. The choice of reserves
depends on the critical agent's new $B$ count.

\par\noindent\emph{Reserve slots when $b_p^+=d$}.\quad
Reserve the $c$ new donor slots
\[
 (\delta,\kappa),(\delta,\kappa+1),\ldots,(\delta,\kappa+c-1).
\]
For any reserved index $q$, we have $q-\kappa\le c-1<r_p\le\rho$.
Its new value satisfies
\[
 \rho(d-1)+q<\rho d+\kappa=F,
\]
so the slot belongs to $T^+$. Its old value is at least
$\rho d+\kappa=F\ge z$. Thus this slot does not belong to $S^-$,
and the same-name map has not used this name. Their second
coordinates differ, making the $c$ images pairwise distinct.

\par\noindent\emph{Reserve slots when $b_p^+=d-1$}.\quad
Reserve the new slots
\[
 (\delta,0),\ldots,(\delta,\kappa-1),\qquad(p,\kappa).
\]
There are $\kappa+1=c$ of them. The donor list is empty if $\kappa=0$.
Every listed donor slot has new value below
$\rho(d-1)+\kappa=F$, while the critical slot is in $T^+$ by
definition. To exclude collisions with the same-name map,
compare each donor slot's old value with $z$:
\begin{align*}
 \rho d+q-z
 &=2\rho+q-\kappa-r_p\\
 &\ge2\rho-\kappa-r_p>0.
\end{align*}
The strict inequality follows from $\kappa<r_p\le\rho$. These old
donor slots are not in $S^-$. The old value of the critical
slot is $F$ if $p\ne\delta$ and $F+\rho$ if $p=\delta$;
in both cases it is at least $z$ and hence also outside $S^-$.

The donor slots have distinct second coordinates, all less than
$\kappa$. Therefore none equals $(p,\kappa)$, even when $p=\delta$.
Every reserved slot is a nonpivot slot because $\delta,p<t$.
All $c$ reserves are consequently distinct and unused.

\par\noindent\emph{The rank bound}.\quad
Map the exceptional pivot slots injectively to any distinct
reserved images. In either case this yields an injection from $S^-$ to
$T^+$, and \eqref{eq:target-size} gives
\[
 |S^-|\le|T^+|\le m_A.
\]
If an old first unselected slot $(j,a_j)$ had value below $z$,
all $m_A$ selected slots would have numerical value at most
that value and would also lie in $S^-$. Including $(j,a_j)$
would give at least $m_A+1$ elements of $S^-$. This contradiction
proves Claim~\ref{claim:slot-rank}.

\par\noindent\emph{Old and new prefix counts}.\quad
Lemma~\ref{lem:a-holders} covers every agent with an $A$ chore.
By \eqref{eq:unsafe}, it remains to consider a $B$-only agent
$i\le t$ and a target $j\ge t$, $j\ne i$, with $b_j\le b_i-2$. Put
$\omega=b_i-1-b_j\ge1$. We need the two estimates
\begin{equation}\label{eq:prefix-facts}
 b_p^+\ge
 \begin{cases}
 b_i-1,&p\ge i,\\
 b_i,&p<i.
 \end{cases}
\end{equation}
There are three possible positions of $i$.

If $i<t$ and $i\ne\delta$, then $b_i^+=b_i$. The new
strict-prefix vector is nonincreasing and balanced, so for
$p<i$ it has $b_p^+\ge b_i^+=b_i$, and for $p\ge i$ it
has $b_p^+\ge b_i^+-1=b_i-1$.

If $i=\delta$, its old count is $d$. Every new strict-prefix
count is at least $d-1=b_i-1$. Every agent before the donor
keeps count $d=b_i$. This is true both for a donor at the last
extra count when $s>0$ and for $\delta=t-1$ when $s=0$ in
\eqref{eq:path-b}. Thus both estimates hold.

If $i=t$, then $p<i$ necessarily. Because $k<\floor{m_B/t}$,
\[
 m_B\ge t(k+1),\qquad
 m_B-k-1\ge(t-1)(k+1).
\]
The new strict prefix balances $m_B-k-1$ chores, so every one
of its counts is at least $k+1>b_i=k$. This gives the required
estimate.

\par\noindent\emph{The remaining EFX inequalities}.\quad
Use \eqref{eq:rank-bound} and \eqref{eq:critical} to obtain
\begin{align*}
 a_j+r_ib_j
 &=(a_j+\rho b_j)-(\rho-r_i)b_j\\
 &\ge\rho b_p^++\kappa-\rho+r_p-(\rho-r_i)b_j.
\end{align*}
Subtract the residual cost $r_i(b_i-1)$. If $p\ge i$, then
$b_p^+\ge b_i-1$, so the resulting difference is at least
\begin{align*}
 &\rho(b_i-1)+\kappa-\rho+r_p
       -(\rho-r_i)b_j-r_i(b_i-1)\\
 &\quad=(\rho-r_i)(b_i-1-b_j)-\rho+\kappa+r_p\\
 &\quad=(\rho-r_i)(\omega-1)+\kappa+r_p-r_i\ge0.
\end{align*}
Here $\rho\ge r_i$, $\omega\ge1$, $\kappa\ge0$, and the sorted order
gives $r_p\ge r_i$.

If $p<i$, use $b_p^+\ge b_i$. The difference is at least
\begin{align*}
 &\rho b_i+\kappa-\rho+r_p
       -(\rho-r_i)b_j-r_i(b_i-1)\\
 &\quad=(\rho-r_i)(b_i-b_j-1)+\kappa+r_p\\
 &\quad=(\rho-r_i)\omega+\kappa+r_p\ge0.
\end{align*}
Thus $r_i(b_i-1)\le a_j+r_ib_j$ in both cases. Every remaining
target is safe, all $B$-only agents are EFX, and the lemma follows.
\end{proof}

\fi
\ifdefined\ExpandedTreatment
\CrossingExample
\fi
\ifdefined\ExpandedTreatment
\section{Completing the Chore Construction}\label{sec:completion}
We prove initial properness, handle segment endpoints, and remove
the orientation assumption by interchanging the types.
\else
\subsection{Segment Endpoints and Type Order}\label{sec:completion}
\fi

\ifdefined\ExpandedTreatment
\paragraph{The initial allocation}\label{sec:initial-proof}
\InitialChoreProof
\fi

\paragraph{Segment endpoints}
\ifdefined\ExpandedTreatment\else
\begin{repeatedlemma}{lem:boundary}
Let $X=W(t,\floor{m_B/t})$ be proper, where $r_t\ge1$.
If $a_t\ge r_t$, then $X$ is EFX. If $a_t<r_t$ and $t<n$,
then $W(t+1,0)$ is proper. The proper endpoint with $t=n$
is always EFX, regardless of the value of $a_n$.
\end{repeatedlemma}
\fi
\ifdefined\ExpandedTreatment
\begin{proof}[Proof of Lemma~\ref{lem:boundary}]
Write $m_B=tq_B+s$, $0\le s<t$. At the endpoint the counts
on $[t]$ are $q_B$ or $q_B+1$, the pivot has $b_t=q_B$, and
the suffix has count zero.

\par\noindent\emph{Outcome 1: the pivot has $a_t\ge r_t$}.\quad
Since $r_t\ge1$, the pivot holds an $A$ chore. All $A$ holders
are EFX by Lemma~\ref{lem:a-holders}. Consider a $B$-only
agent $i<t$. Targets $j\le t$ are safe because their $B$
counts differ from $b_i$ by at most one. For $j>t$, use the
pivot's last selected slot and \eqref{eq:wf} to get
\[
 a_j\ge a_t-1+r_tq_B\ge r_tq_B.
\]
The second inequality holds because $a_t\ge1$. Since
$b_i\le q_B+1$ and $r_i\le r_t$,
\[
 r_i(b_i-1)\le r_iq_B\le r_tq_B\le a_j.
\]
This proves all its comparisons with the suffix. The pivot
cannot be $B$-only in this outcome, and empty bundles are harmless.
Thus $X$ is EFX.

\par\noindent\emph{Outcome 2: the pivot can be passed}.\quad
Suppose $a_t<r_t$ and $t<n$. The old properness inequalities
now extend to every $i\le t$. The next allocation $W(t+1,0)$ has
the same vector $b$ but a larger or equal water-filling parameter,
from $\rho=r_t$ to $\sigma=r_{t+1}$. Write
$a^\rho=\WF_\rho(b)$ and $a^\sigma=\WF_\sigma(b)$.
We must prove $a_i^\sigma<r_i$ for every $i\le t$.

For each agent, consider the first slot whose selection would
violate its properness threshold. We prove that its rank cannot
decrease as the parameter changes from $\rho$ to $\sigma$.
Since the slot is initially unselected, it then remains unselected.

Suppose otherwise and choose $p\le t$ with $a_p^\sigma\ge r_p$.
Set $\kappa=\ceil{r_p}-1$, so $0\le \kappa<r_p\le\rho$. The slot
$(p,\kappa)$ is selected at $\sigma$ but not at $\rho$. Let $P_\lambda$
be the set of strict predecessors of $(p,\kappa)$ in the full slot
order at parameter $\lambda$, for $\lambda\in\{\rho,\sigma\}$.
We show
\begin{equation}\label{eq:predecessor-inclusion}
 P_\rho\subseteq P_\sigma.
\end{equation}

Fix $(i,q')\in P_\rho$. Its numerical value relative to the
critical slot at a variable parameter $\lambda$ is
\[
 \lambda(b_i-b_p)+q'-\kappa.
\]
If $b_i\le b_p$, this difference cannot increase as $\lambda$
increases. A strict numerical predecessor remains strict;
a tied predecessor either becomes strict or stays tied with
the same favorable index order. Thus $(i,q')\in P_\sigma$.

If $b_i>b_p$, then $i$ lies in the balanced prefix: the suffix
has zero count and cannot have a larger count than $b_p\ge0$.
Hence $b_i=b_p+1$. At the old parameter its relative value is
\[
 \rho+q'-\kappa>0,
\]
because $q'\ge0$ and $\kappa<\rho$. It could not have belonged to
$P_\rho$ at all. This excludes the second case and proves
\eqref{eq:predecessor-inclusion}.

Ranks begin at one, so
\[
 \rank_\rho(p,\kappa)=|P_\rho|+1
 \le |P_\sigma|+1=\rank_\sigma(p,\kappa).
\]
Selection at $\sigma$ would imply $\rank_\sigma(p,\kappa)\le m_A$
and therefore selection at $\rho$, a contradiction. Properness
is preserved at the new pivot. This argument allows $t=1$
and allows $\sigma=\rho$.

\par\noindent\emph{Outcome 3: the final pivot}.\quad
At $t=n$ every pair of $B$ counts differs by at most one.
For every $B$-only agent $i$ and every target $j$,
\[
 r_i(b_i-1)\le r_ib_j\le a_j+r_ib_j.
\]
Every $A$ holder is covered by Lemma~\ref{lem:a-holders}.
Thus the endpoint is EFX even if $a_n<r_n$ and there is no
further pivot. This proves all three assertions.
\end{proof}
\else
\begin{proof}
Write $m_B=tq_B+s$, $0\le s<t$. At the endpoint the counts
on $[t]$ are $q_B$ or $q_B+1$, the pivot has $b_t=q_B$, and
the suffix has count zero.

\par\noindent\emph{Outcome 1: the pivot has $a_t\ge r_t$}.\quad
Since $r_t\ge1$, the pivot holds an $A$ chore. All $A$ holders
are EFX by Lemma~\ref{lem:a-holders}. Consider a $B$-only
agent $i<t$. Targets $j\le t$ are safe because their $B$
counts differ from $b_i$ by at most one. For $j>t$, use the
pivot's last selected slot and \eqref{eq:wf} to get
\[
 a_j\ge a_t-1+r_tq_B\ge r_tq_B.
\]
The second inequality holds because $a_t\ge1$. Since
$b_i\le q_B+1$ and $r_i\le r_t$,
\[
 r_i(b_i-1)\le r_iq_B\le r_tq_B\le a_j.
\]
This proves all its comparisons with the suffix. The pivot
cannot be $B$-only in this outcome, and empty bundles are harmless.
Thus $X$ is EFX.

\par\noindent\emph{Outcome 2: the pivot can be passed}.\quad
Suppose $a_t<r_t$ and $t<n$. The old properness inequalities
now extend to every $i\le t$. The next allocation $W(t+1,0)$ has
the same vector $b$ but a larger or equal water-filling parameter,
from $\rho=r_t$ to $\sigma=r_{t+1}$. Write
$a^\rho=\WF_\rho(b)$ and $a^\sigma=\WF_\sigma(b)$.
We must prove $a_i^\sigma<r_i$ for every $i\le t$.

For each agent, consider the first slot whose selection would
violate its properness threshold. We prove that its rank cannot
decrease as the parameter changes from $\rho$ to $\sigma$.
Since the slot is initially unselected, it then remains unselected.

Suppose otherwise and choose $p\le t$ with $a_p^\sigma\ge r_p$.
Set $\kappa=\ceil{r_p}-1$, so $0\le \kappa<r_p\le\rho$. The slot
$(p,\kappa)$ is selected at $\sigma$ but not at $\rho$. Let $P_\lambda$
be the set of strict predecessors of $(p,\kappa)$ in the full slot
order at parameter $\lambda$, for $\lambda\in\{\rho,\sigma\}$.
We show
\begin{equation}\label{eq:predecessor-inclusion}
 P_\rho\subseteq P_\sigma.
\end{equation}

Fix $(i,q')\in P_\rho$. Its numerical value relative to the
critical slot at a variable parameter $\lambda$ is
\[
 \lambda(b_i-b_p)+q'-\kappa.
\]
If $b_i\le b_p$, this difference cannot increase as $\lambda$
increases. A strict numerical predecessor remains strict;
a tied predecessor either becomes strict or stays tied with
the same favorable index order. Thus $(i,q')\in P_\sigma$.

If $b_i>b_p$, then $i$ lies in the balanced prefix: the suffix
has zero count and cannot have a larger count than $b_p\ge0$.
Hence $b_i=b_p+1$. At the old parameter its relative value is
\[
 \rho+q'-\kappa>0,
\]
because $q'\ge0$ and $\kappa<\rho$. It could not have belonged to
$P_\rho$ at all. This excludes the second case and proves
\eqref{eq:predecessor-inclusion}.

Ranks begin at one, so
\[
 \rank_\rho(p,\kappa)=|P_\rho|+1
 \le |P_\sigma|+1=\rank_\sigma(p,\kappa).
\]
Selection at $\sigma$ would imply $\rank_\sigma(p,\kappa)\le m_A$
and therefore selection at $\rho$, a contradiction. Properness
is preserved at the new pivot. This argument allows $t=1$
and allows $\sigma=\rho$.

\par\noindent\emph{Outcome 3: the final pivot}.\quad
At $t=n$ every pair of $B$ counts differs by at most one.
For every $B$-only agent $i$ and every target $j$,
\[
 r_i(b_i-1)\le r_ib_j\le a_j+r_ib_j.
\]
Every $A$ holder is covered by Lemma~\ref{lem:a-holders}.
Thus the endpoint is EFX even if $a_n<r_n$ and there is no
further pivot. This proves all three assertions.
\end{proof}
\fi

\ifdefined\ExpandedTreatment
\paragraph{How the endpoint lemma is used}
In particular, if $t<n$, $E_t$ is proper, and $S_{t+1}$ is
improper, then $E_t$ is EFX. By the second assertion of
Lemma~\ref{lem:boundary}, the inequality $a_t(E_t)<r_t$
would make $S_{t+1}$ proper. This contradicts the assumption.
Hence $a_t(E_t)\ge r_t$, and the first assertion proves EFX. This is the endpoint counterpart of the
crossing lemma. It concerns $E_t$, not an arbitrary allocation
inside the segment.
\fi

\ifdefined\ExpandedTreatment
\paragraph{Correctness in the chosen orientation}
We now give the complete correctness argument for
Algorithm~\ref{alg:chores}, assuming \eqref{eq:orientation}.
Write $t_0=L+1$. Lemma~\ref{lem:start} proves that $S_{t_0}$ is
proper. If $S_n$ is proper, the algorithm chooses $t=n$. Otherwise,
the first search starts with $\ell=t_0$ and $u=n$, maintaining
\[
 S_\ell\text{ proper},\qquad S_u\text{ improper},\qquad\ell<u.
\]
When the midpoint $S_h$ is proper, replacing $\ell$ by $h$
preserves both endpoint properties. Otherwise replacing $u$ by
$h$ does so. Each update halves the interval length, rounded up.
The search stops with $u=\ell+1$ and chooses $t=\ell$.
No property of the untested starts is required.

In both branches, $S_t$ is proper. Moreover, either $t=n$, or
$S_{t+1}$ is improper. Now inspect $E_t$. If it is proper and
$t=n$, the last assertion of Lemma~\ref{lem:boundary} proves
EFX. If it is proper and $t<n$, suppose that $a_t(E_t)<r_t$.
The continuation assertion of that lemma would make $S_{t+1}$
proper, a contradiction. Thus $a_t(E_t)\ge r_t$, and the first
assertion of the same lemma proves EFX. This justifies returning
a proper $E_t$ even when earlier segments have been skipped.

Suppose instead that $E_t$ is improper. Since $S_t$ is proper,
they are distinct allocations. Therefore $t\ge2$ and $k_t>0$:
the segment at $t=1$ is a singleton, as is any segment with
$k_t=0$. The second search starts with $\ell=0$, $u=k_t$, and
$X=W(t,\ell)$. It maintains
\begin{equation}\label{eq:bracket-invariant}
 W(t,\ell)\text{ proper},\qquad W(t,u)\text{ improper},
 \qquad\ell<u.
\end{equation}
A proper midpoint replaces the lower endpoint and the retained
$X$; an improper midpoint replaces only the upper endpoint.
Again the interval length is halved at each step. On termination
$u=\ell+1$, so Lemma~\ref{lem:crossing} proves EFX of $X$.
Neither search assumes monotonicity of properness.

Both searches are finite. Every returned allocation is complete,
proper, and has $b_j=0$ for $j>t$. Hence
Proposition~\ref{cor:proper-po} gives PO.

\paragraph{Reversing the orientation}
Interchanging the types and reversing the agent order turns the
one-sided theorem's zero-$B$ suffix into a zero-$A$ prefix. Its
bound on an $A$ count becomes the threshold bound on the cost
of a $B$ stock in the original instance.

Suppose \eqref{eq:orientation} fails. Interchange the types and
reverse the sorted order of the agents. New agent $u$ corresponds
to old agent $i=n+1-u$. After dividing its costs by $r_i$, the
new normalized data are
\begin{equation}\label{eq:mirror-data}
 r'_u=1/r_{n+1-u},\qquad m'_A=m_B,\quad m'_B=m_A.
\end{equation}
The new ratios are again nondecreasing. Indeed, replacing each $r_i$ by $1/r_i$
reverses the old order, and reversing the indices restores a
nondecreasing sequence. Let $E_0=|\{i:r_i=1\}|$ and
$G=|\{i:r_i>1\}|$, so $H=G+E_0$.
The new group sizes are
\[
 L'=G,\qquad H'=L+E_0.
\]
An old ratio above one becomes a new ratio below one. An old
ratio below one becomes a new ratio above one. Ratios equal to
one remain equal to one and belong to the weakly-above-one group
in both instances. This accounts for the $E_0$ term in $H'$.

If $H=0$, all old ratios are below one and all new ratios are
above one. Then $L'=0$, $H'=n\ge1$, and the numerical condition
holds automatically. Otherwise failure means
$m_B(G+E_0)<m_AL$. This is possible only if $L>0$, so $H'\ge1$.
Moreover,
\begin{align*}
 m'_BH'&=m_A(L+E_0)\ge m_AL\\
       &>m_B(G+E_0)\ge m_BG=m'_AL'.
\end{align*}
Thus both parts of the orientation condition hold for the new
instance. Apply the construction to obtain an EFX allocation
$(a',b')$ and a pivot $s$ with
\[
 a'_u<r'_u\quad(u<s),\qquad b'_u=0\quad(u>s).
\]

Return to the original coordinates by putting
\begin{equation}\label{eq:mirror-back}
 a_i=b'_{n+1-i},\qquad b_i=a'_{n+1-i},
 \qquad t=n+1-s.
\end{equation}
If $i<t$, the corresponding $u$ is greater than $s$, giving
$a_i=b'_u=0<r_i$. If $i>t$, then $u<s$ and
$b_i=a'_u<r'_u=1/r_i$, giving $r_ib_i<1$. The returned
allocation is threshold-proper in the original order.

To track the physical chores, $a'_u$ counts new $A'$ chores, which
are old $B$ chores, whereas $b'_u$ counts new $B'$ chores, which
are old $A$ chores. For an original bundle $(a_i,b_i)$ and its
transformed representation $(a'_u,b'_u)=(b_i,a_i)$, the costs obey
\[
 a'_u+r'_u b'_u
 =b_i+\frac{a_i}{r_i}
 =\frac{a_i+r_i b_i}{r_i}.
\]
The same identity holds for every target bundle evaluated by
this agent, and after deleting any corresponding physical chore.
Thus the transformation preserves the own-deletion inequalities
as well as comparisons of complete allocations.

Positive rescaling preserves EFX and Pareto comparisons. Undo the
sorting permutation to restore the input agent labels.

We have therefore proved existence in Theorem~\ref{thm:main}:
one of the two orientations satisfies \eqref{eq:orientation},
the algorithm returns a proper EFX allocation there, and the
inverse transformation preserves both properties. In particular,
the output is threshold-proper in the original ratio order as well.
The remaining assertion is the running time.

\else
\paragraph{Choosing the orientation}
Suppose that \eqref{eq:orientation} fails in the original type
order. We show that it holds after swapping the types and reversing
the agent order. Write $G=|\{i:r_i>1\}|$ and
$E_0=|\{i:r_i=1\}|$, so $H=G+E_0$.
After swapping types and reversing the order,
\[
 r'_u=1/r_{n+1-u},\quad
 (m'_A,m'_B)=(m_B,m_A),\quad (L',H')=(G,L+E_0).
\]
If $H=0$, then $L'=0$ and $H'=n$. Otherwise failure of
\eqref{eq:orientation} means $m_B(G+E_0)<m_AL$, and hence
\[
 m'_BH'=m_A(L+E_0)>m_BG=m'_AL',\qquad H'\ge1.
\]
Thus the swapped instance satisfies the condition. Swapping back
replaces $(a'_u,b'_u)$ by $(b'_u,a'_u)$ and multiplies this
agent's costs by the positive number $r_{n+1-u}$, preserving
EFX and PO. Together with the lemmas above, this justifies the
preprocessing used in Theorem~\ref{thm:main}.

\fi
\ifdefined\ExpandedTreatment
\subsection{Running Time}\label{sec:implementation}
As in the two-type goods algorithm
\citep[Theorem 5]{DavidiukEtAl2026}, we count each arithmetic
operation, comparison, and floor or ceiling operation as
a constant-time step.

The two searches use $O(\log n+\log m_B)$ allocation queries.
We show that each query, including its properness test, takes
constant time on preprocessed data. As in the goods
algorithm~\citep[Theorem 5]{DavidiukEtAl2026}, the key is to store
intervals of agents with identical bundles rather than list all
bundles at every query.

\subsubsection{Computing a Water-Filled Allocation}
Fix $\rho\ge1$ and the $B$ counts $b_1,\ldots,b_n$. Put
$h_i=\rho b_i$. If $m_A=0$, return the zero vector. Otherwise,
find the level $h$ satisfying
\begin{equation}\label{eq:water-level}
 \sum_{i=1}^n\max\{0,h-h_i\}=m_A.
\end{equation}
This is the level obtained by allowing the $A$ chores to be divided.
We use it only to compute the integral allocation.

Now set
\begin{equation}\label{eq:water-rounding}
 d_i=\floor{\max\{0,h-h_i\}},\qquad
 R=m_A-\sum_i d_i.
\end{equation}
Start with $a_i=d_i$ and increment the counts of the first $R$
agents ordered by $(h_i+d_i,-i)$. We first prove that this rule
gives exactly $\WF_\rho(b)$; then we implement it without listing
the individual agents or sorting $n$ slots.

Let $I=\{i:h_i<h\}$. By~\eqref{eq:water-level},
\[
 R=\sum_{i\in I}(h-h_i-d_i),\qquad 0\le R<|I|\le n.
\]
Every slot already selected by the counts $d_i$ has value at most
$h-1$. Every unselected slot has value strictly greater than $h-1$:
for $i\in I$, the first such value is
$h_i+d_i=h-\{h-h_i\}>h-1$, where $\{x\}=x-\floor{x}$;
for $i\notin I$, it is $h_i\ge h$.
Hence all the initially selected slots precede all unselected ones.

For every $i\in I$, the next slot has value at most $h$.
There are more than $R$ such agents. On the other hand, the
\emph{second} unselected slot of every agent has value greater
than $h$. Therefore the next $R$ slots in the full order belong
to distinct agents and are exactly the $R$ smallest first-unselected
slots. The stated order selects these slots with the prescribed
index rule. If $R=0$, no additional slot is needed.
Thus the procedure returns the same allocation as assigning the
$A$ chores one by one.

\subsubsection{Constant-Size Representation}
For $W(t,k)$ with $t\ge2$, the $B$ counts are constant on the
nonempty intervals among
\[
 [1,s],\quad[s+1,t-1],\quad\{t\},\quad[t+1,n],
\]
where $s$ is defined in~\eqref{eq:path-b}. At $t=1$ there are
at most two such intervals. Call these groups $g=1,\ldots,p$,
where $p\le4$. Each is described by its left and right indices,
its length $N_g$, and its common base load $\eta_g=r_tb_i$.
All these data follow from $(t,k)$ in constant time.

Sort the at most four groups by increasing $\eta_g$.
For the first $j$ groups let
\[
 M_j=\sum_{g=1}^j N_g,\qquad
 H_j=\sum_{g=1}^j N_g\eta_g,\qquad
 h^{(j)}=\frac{m_A+H_j}{M_j}.
\]
Choose the first $j$ for which $j=p$ or
$h^{(j)}\le\eta_{j+1}$, and set $h=h^{(j)}$.
For $j=1$, positivity of $m_A$ gives $h^{(1)}>\eta_1$.
For $j>1$, the preceding failed test gives
$m_A+H_{j-1}>M_{j-1}\eta_j$; adding $N_j\eta_j$ proves
$h^{(j)}>\eta_j$. All included bases are therefore below $h$,
and all excluded bases are at least $h$. Thus
\[
 \sum_{g=1}^p N_g\max\{0,h-\eta_g\}=m_A,
\]
which is exactly~\eqref{eq:water-level}. Equal base loads cause
no ambiguity, and the entire calculation takes constant time.

Within group $g$, the rounded count is
$d_g=\floor{\max\{0,h-\eta_g\}}$. Compute
$R=m_A-\sum_gN_gd_g$ and order the groups by their next-slot
values $\eta_g+d_g$. For equal values, put the group with larger
indices first. Distinct groups are disjoint index intervals, so
this orders every tie consistently with the water-filling rule.
Process the groups in this order: in a group of length $N_g$,
give one extra $A$ chore to its last $\min\{R,N_g\}$ agents,
and reduce $R$ by that number. The rounding argument above shows
that no agent needs a second extra chore.

Each original group consequently splits into at most two intervals,
with counts $d_g$ and $d_g+1$. The allocation is represented by at
most eight contiguous intervals carrying identical pairs $(a_i,b_i)$.
Sorting and processing a constant number of groups takes $O(1)$
time, including reconstructing their index order.

To test properness, intersect these intervals with $[1,t-1]$.
On a nonempty resulting interval with first index $v$ and common
$A$ count $a$, the condition for all its agents is equivalent to
$a<r_v$, since the ratios are nondecreasing. There are at most
eight tests. The suffix condition holds automatically because
$b_i=0$ for $i>t$. Thus a query and its properness test both take
$O(1)$ time. This bound uses the special form of $W(t,k)$, not
an arbitrary vector of $B$ counts.

\subsubsection{The Search Along the Path}
The first search halves an interval of at most $n$ pivot indices.
It makes $O(\log n)$ queries. Once the pivot is chosen, the
second search, if needed, halves an interval of at most $m_B$
integer counts, making $O(\log m_B)$ queries. Testing $S_n$
and $E_t$ adds only a constant number. Because each query costs
$O(1)$, the search takes $O(\log n+\log m_B)$ time and
returns a constant-size description of the allocation.

\paragraph{Total running time}
Normalizing and sorting the agents takes $O(n\log n)$ time.
Counting ratios below and equal to one, choosing the orientation,
and reversing the order if needed take $O(n)$ additional time.
Restoring the type orientation and agent labels, and writing the
$2n$ output counts, take $O(n)$ time.
Since either type has at most $m=m_A+m_B$ chores, the bound in
either orientation is
\begin{equation}\label{eq:runtime}
 O\bigl(n\log n+\log m\bigr).
\end{equation}
Together with correctness, this proves the running-time assertion
of Theorem~\ref{thm:main}.
\else
\fi

%% file: 05_mixed.tex
\ifdefined\ExpandedTreatment
\section{One Type of Goods and One Type of Chores}\label{sec:mixed}
We now consider a different two-type problem. The set to be allocated
contains $m_A$ goods of type $A$ and $m_B$ chores of type $B$.
Every agent values an $A$ good positively and a $B$ chore negatively,
but agents may disagree about their relative values. Utilities
are additive and are maximized, in contrast to the costs minimized
in the preceding sections.

Write $v_i(A)=\alpha_i>0$ and $v_i(B)=-\beta_i<0$.
A complete allocation is again represented by nonnegative integer
pairs $X_i=(a_i,b_i)$ summing to $m_A$ goods and $m_B$ chores.
Before normalizing the utilities, we specify the fairness notion.

An allocation is PO if no complete reallocation weakly increases
every agent's utility and strictly increases at least one.

\paragraph{Normalization}
Divide agent $i$'s utilities by $\alpha_i$ and sort agents by
$\lambda_i=\beta_i/\alpha_i$, retaining their original labels.
As before, positive rescaling preserves EFX and PO. Henceforth,
\[
 v_i(a,b)=a-\lambda_i b,\qquad
 0<\lambda_1\le\cdots\le\lambda_n.
\]
In this notation the two requirements in Definition~\ref{def:mixed-efx}
are exactly
\begin{align}
 v_i(X_i)&\ge v_i(X_j)-1 &&\text{if }a_j>0,
       \label{eq:mx-good}\\
 v_i(X_i)+\lambda_i&\ge v_i(X_j) &&\text{if }b_i>0.
       \label{eq:mx-chore}
\end{align}
We refer to their conjunction simply as EFX throughout this section.

With one agent there is nothing to choose. If a type is absent,
balanced counts of the other type give EFX and PO. We therefore
assume $n\ge2$ and $m_A,m_B\ge1$. The arguments below use common,
strict signs; they do not address a type that some agents regard
as a good and others as a chore.

\paragraph{A sufficient condition for PO}
Agent 1 dislikes chores least relative to a good. Suppose every
other agent's entire chore load costs less than one good.
Such an agent cannot give up a good in any Pareto improvement,
even if relieved of all its chores. Conservation then leaves
no way to improve agent 1 without hurting someone else.

\begin{lemma}[Small-load certificate]\label{lem:mx-po}
If a complete allocation satisfies $\lambda_i b_i<1$ for every
$i\ge2$, it is PO. There is no bound on $b_1$.
\end{lemma}
\begin{proof}
Let $Y$ be a complete reallocation that weakly improves every agent,
and write $\Delta a_i=a_i(Y)-a_i(X)$ and
$\Delta b_i=b_i(Y)-b_i(X)$. If an agent $i\ge2$ lost a good,
integrality would give $\Delta a_i\le-1$. Since it cannot give
up more than its original $b_i$ chores, $\Delta b_i\ge-b_i$, and
\[
 \Delta a_i-\lambda_i\Delta b_i
 \le-1+\lambda_i b_i<0,
\]
contrary to weak improvement. Thus $\Delta a_i\ge0$ for $i\ge2$.
Weak improvement and the sorted ratios now imply
\begin{equation}\label{eq:mx-delta-chain}
 \Delta b_i\le\frac{\Delta a_i}{\lambda_i}
              \le\frac{\Delta a_i}{\lambda_1}
 \quad(i\ge2).
\end{equation}
Nonnegativity of $\Delta a_i$ is essential for the second inequality.
Conservation and agent 1's weak improvement give
\[
 -\sum_{i\ge2}\Delta a_i
 =\Delta a_1\ge\lambda_1\Delta b_1
 =-\lambda_1\sum_{i\ge2}\Delta b_i.
\]
Hence
\[
 \sum_{i\ge2}\Delta a_i
 \le\lambda_1\sum_{i\ge2}\Delta b_i
 \le\sum_{i\ge2}\Delta a_i.
\]
Every inequality is an equality. In particular the nonnegative
quantities $\Delta a_i/\lambda_1-\Delta b_i$ sum to zero, so
each is zero. The middle term in \eqref{eq:mx-delta-chain} must
equal both endpoints, yielding $\Delta a_i=\lambda_i\Delta b_i$
for every $i\ge2$. Equality in agent 1's condition gives the
same statement for that agent. Thus no utility increases strictly,
and $Y$ is not a Pareto improvement.
\end{proof}

The strict inequality matters. For $\lambda=(1/2,1)$, the
allocation $((0,0),(1,1))$ gives utilities $(0,0)$ and satisfies
$\lambda_2b_2=1$. Giving both the good and the chore to agent 1
instead changes the utilities to $(1/2,0)$. Thus equality is
not sufficient for this PO criterion.

\paragraph{The construction}
We choose between two methods according to the utility
$m_A-\lambda_1m_B$ of the whole set at agent 1.
If it is negative, we represent each agent's chores by the
chores it does not receive and apply the two-type goods theorem.
If it is nonnegative, we can compensate agent 1 for all chores
with goods. We distribute the remaining goods almost equally,
and consider a minimal balanced transfer of chores to the agents
with an extra good. The small-load lemma decides whether to keep
this transfer or use a second allocation with all chores at agent 1.

\begin{theorem}\label{thm:mixed}
For two types with one good type and one chore type of
nonzero additive values for every agent, a complete
EFX and PO allocation exists. For $n\ge2$ and $m_A,m_B\ge1$,
Algorithm~\ref{alg:mixed}, including normalization and sorting,
finds one in $O(n\log n+\log m)$ time, where $m=m_A+m_B$.
The remaining cases are handled by balanced counts as described above.
\end{theorem}

The algorithm below is stated after normalization, sorting, and
handling the trivial cases. The parameters in its direct branch
are motivated in Section~\ref{sec:mx-direct}. An auxiliary goods
allocation is first expressed in the original auxiliary type
labels before its counts are complemented.

\begin{algorithm}[tbp]
\caption{One common good type and one common chore type}
\label{alg:mixed}
\begin{algorithmic}[1]
\Require $0<\lambda_1\le\cdots\le\lambda_n$, $n\ge2$,
$m_A,m_B\ge1$.
\If{$m_A-\lambda_1m_B<0$}
 \State Find a goods EFX+PO allocation $Z_i=(a_i,\zeta_i)$
 \Statex \hspace{\algorithmicindent} of $m_A$ goods $A$ and $(n-1)m_B$ goods $B^\dagger$,
 \Statex \hspace{\algorithmicindent} with values $1$ and $\lambda_i$.
 \State Set $X_i\gets(a_i,m_B-\zeta_i)$ for every $i$.
 \State Restore agent labels and \Return $X$.
\EndIf
\State $C\gets\ceil{\lambda_1m_B}-1$.
\State $q_0\gets\floor{(m_A-C-1)/n}$;
       $\tau\gets m_A-C-1-nq_0$.
\State Give every agent $q_0$ goods and no chores.
\State Give agent 1 another $C+1$ goods and all $m_B$ chores.
\State Give one extra good to each agent in
       $\mathcal K=\{2,\ldots,\tau+1\}$.
\State \textbf{if} $\tau=0$ \textbf{then} restore labels and \Return this allocation.
\State $D\gets\max\{0,m_B-1-\floor{C/\lambda_1}\}$.
\State $w\gets D-\floor{D/(\tau+1)}$.
\State Move $w$ chores from agent 1 to $\mathcal K$ in balanced
\Statex \hspace{\algorithmicindent} counts $b_i$, with extra chores at smaller indices.
\If{$\lambda_i b_i<1$ for every $i\in\mathcal K$}
 \State Restore labels and \Return this allocation.
\EndIf
\State Return all chores to agent 1.
\State Move one good from agent $\tau+1$ to agent 1.
\State Restore labels and \Return the resulting allocation.
\end{algorithmic}
\end{algorithm}

\begin{proof}[Proof sketch]
For the complement branch, Lemma~\ref{lem:mx-capacity} shows
that every auxiliary $B^\dagger$ count is at most $m_B$, so
complementing the counts is feasible. Lemma~\ref{lem:mx-complement}
then preserves PO and both EFX deletion requirements.

For the direct branch, Lemma~\ref{lem:mx-zero} handles $\tau=0$.
Otherwise, Lemma~\ref{lem:mx-feasible} gives the minimal feasible
transfer $w$, and Lemma~\ref{lem:mx-minimality} gives the strict
inequality needed to compare its recipients with agent 1.
If all noncentral loads are less than one, Lemma~\ref{lem:mx-first}
proves EFX, while Lemma~\ref{lem:mx-po} supplies PO.

If instead a load reaches one, the integral bound of
Lemma~\ref{lem:mx-bound} gives a lower bound on
$\lambda_{\tau+1}m_B$.
Lemma~\ref{lem:mx-fallback} uses this bound to prove EFX of the
allocation with all chores and one more good at agent 1; its
PO follows from the same small-load lemma, now with zero loads
outside agent 1. Section~\ref{sec:mx-runtime} proves the time bound.
\end{proof}

\subsection{Complementing Chores into Goods}\label{sec:mx-complement}
This specializes the duality of Gafni et al.~\citeyearpar{GafniEtAl2023}.
The capacity lemma below lets us use an unconstrained goods allocation.
Suppose $m_A\le\lambda_1m_B$. This includes equality, although
Algorithm~\ref{alg:mixed} chooses the direct branch there.
For a mixed allocation, define
\[
 \zeta_i=m_B-b_i.
\]
The number $\zeta_i$ counts the chores that agent $i$ does not
receive. Each physical chore is absent from exactly $n-1$
bundles, so these counts satisfy
\[
 \sum_i\zeta_i=(n-1)m_B.
\]
Moreover,
\[
 a_i-\lambda_i b_i
 =a_i+\lambda_i\zeta_i-\lambda_i m_B.
\]
For each evaluator, replacing assigned chores by their complement
therefore changes utility by a constant and turns the second
type into a positive type.

This suggests an auxiliary instance with $m_A$ goods of type $A$
and $(n-1)m_B$ goods of type $B^\dagger$, with utilities
\[
 w_i(a,\zeta)=a+\lambda_i\zeta.
\]
The auxiliary goods are bookkeeping devices: we are not initially
assigning every physical chore to every agent. Apply the two-type
goods algorithm of Davidiuk et al.~\citeyearpar[Theorem 5, including
preprocessing]{DavidiukEtAl2026} to obtain a complete EFX+PO
allocation $Z_i=(a_i,\zeta_i)$.

To reverse the transformation, we would set $b_i=m_B-\zeta_i$.
The auxiliary instance has no explicit capacities, so this is
not automatically nonnegative. The following lemma is where
the assumption $m_A\le\lambda_1m_B$ is used.

\begin{lemma}[Capacity of the auxiliary allocation]\label{lem:mx-capacity}
For $n\ge2$, $m_A,m_B\ge1$, and $\lambda_1\ge m_A/m_B$,
every EFX allocation of the auxiliary instance has
$\zeta_i\le m_B$ for all $i$.
\end{lemma}
\begin{proof}
Suppose instead that $\zeta_h\ge m_B+1$. For any
$i\ne h$, goods-EFX after deleting a $B^\dagger$ from $Z_h$ gives
\[
 a_i+\lambda_i \zeta_i
 \ge a_h+\lambda_i(\zeta_h-1)\ge\lambda_i m_B.
\]
Thus $a_i/\lambda_i+\zeta_i\ge m_B$ for all $i\ne h$; for $h$
the same expression is at least $m_B+1$. Summing gives a value
strictly greater than $nm_B$. On the other hand,
\begin{align*}
 \sum_i a_i/\lambda_i+\sum_i \zeta_i
 &\le\frac{m_A}{\lambda_1}+(n-1)m_B\\
 &\le nm_B,
\end{align*}
a contradiction. This also proves the bound at
$\lambda_1=m_A/m_B$.
\end{proof}

\begin{lemma}[Complement reduction]\label{lem:mx-complement}
Under the assumptions of Lemma~\ref{lem:mx-capacity}, if $Z$ is
a complete EFX and PO allocation of the auxiliary goods instance,
then $X_i=(a_i,m_B-\zeta_i)$ is a complete EFX and PO allocation
of the mixed instance.
\end{lemma}
\begin{proof}
\par\noindent\emph{Feasibility and utility correspondence}.\quad
Set $b_i=m_B-\zeta_i$. All counts are nonnegative integers, and
\[
 \sum_i b_i=nm_B-(n-1)m_B=m_B.
\]
Therefore $X_i=(a_i,b_i)$ is a feasible complete mixed allocation.
For every evaluating agent $i$ and every bundle index $j$,
\begin{equation}\label{eq:mx-affine}
 v_i(X_j)=a_j-\lambda_i(m_B-\zeta_j)
         =w_i(Z_j)-\lambda_i m_B.
\end{equation}
The subtracted constant depends on the evaluator, not on the bundle.

\par\noindent\emph{Preservation of Pareto optimality}.\quad
Every complete mixed reallocation $Y$ has $0\le b_j(Y)\le m_B$.
It consequently gives nonnegative complements
$\zeta_j(Y)=m_B-b_j(Y)$ summing to $(n-1)m_B$. These complements
are a feasible auxiliary goods allocation. Equation~\eqref{eq:mx-affine}
preserves every weak and strict utility comparison between $X$
and $Y$. A Pareto improvement over $X$ would therefore improve
$Z$, contradicting its PO.

\par\noindent\emph{Preservation of good-deletion EFX}.\quad
If $a_j>0$, goods-EFX gives $w_i(Z_i)\ge w_i(Z_j)-1$.
Subtracting $\lambda_i m_B$ from both sides yields
\eqref{eq:mx-good}.

\par\noindent\emph{Preservation of chore-deletion EFX}.\quad
Suppose $b_i>0$ and $j\ne i$. Completeness and integrality imply
$b_j\le m_B-1$, so $\zeta_j=m_B-b_j\ge1$. A $B^\dagger$ good can therefore
be deleted from $Z_j$, giving
\[
 w_i(Z_i)\ge w_i(Z_j)-\lambda_i.
\]
Use \eqref{eq:mx-affine} and rearrange to obtain
$v_i(X_i)+\lambda_i\ge v_i(X_j)$, exactly \eqref{eq:mx-chore}.
The implication relies on a chore in the \emph{own} mixed bundle
guaranteeing a complement good in every \emph{other} goods bundle.
This proves the lemma.

\end{proof}

\subsection{A Direct Construction}\label{sec:mx-direct}
Assume $m_A-\lambda_1m_B\ge0$. There are enough goods to compensate
agent 1 for all chores, because this agent has the smallest cost
of a chore relative to a good. We first put all chores at agent 1
and reserve enough goods to cover their cost. The remaining goods
are shared as evenly as possible. Only the recipients of an extra
good can then be envied by agent 1.

The number of reserved goods is
\[
 C+1=\ceil{\lambda_1m_B}.
\]
It is positive, so $C\ge0$, and it is at most $m_A$.
Divide the remaining number of goods by $n$:
\begin{equation}\label{eq:mx-parameters}
 \begin{aligned}
 q_0&=\floor{\frac{m_A-(C+1)}{n}},\\
 \tau&=m_A-(C+1)-nq_0,\qquad
 \theta=C+1-\lambda_1m_B.
 \end{aligned}
\end{equation}
Thus $q_0\ge0$, $0\le\tau\le n-1$, and $0\le\theta<1$.
Give every agent $q_0$ goods, give one extra good to agents
$2,\ldots,\tau+1$, and give the reserved $C+1$ goods to agent 1.
The latter agent also receives all $m_B$ chores. The identity
\begin{equation}\label{eq:mx-identity}
 C+1=\lambda_1m_B+\theta
\end{equation}
shows that its utility is $q_0+\theta$. The other agents have
utility $q_0+1$ or $q_0$ and hold no chores.

Equivalently,
$m_A-\lambda_1m_B=nq_0+\tau+\theta$, so
$q_0=\floor{(m_A-\lambda_1m_B)/n}$. This explains why the same
baseline can be obtained by first dividing the total utility at
agent 1 by $n$. The compensation interpretation also explains
the remainder: $\tau$ counts extra-good recipients, whereas
$\theta$ is a fractional utility, not a number of goods.

Agent 1 does not envy a baseline-only bundle, and deleting the
extra good of any other agent already removes its envy. The
possible defect is its own-chore deletion: the gain $\lambda_1$
from removing one chore may not bridge the gap to $q_0+1$.
We will transfer the minimum number of chores needed to fix
these comparisons, balanced among the extra-good recipients.

\begin{lemma}[No extra-good recipients]\label{lem:mx-zero}
If $\tau=0$, the initial allocation is EFX and PO.
\end{lemma}
\begin{proof}
Give $(m_A-(n-1)q_0,m_B)$ to agent 1 and $(q_0,0)$ to every other
agent. Agent 1's utility is $q_0+\theta\ge q_0$, so it envies
nobody and satisfies both deletion tests. Each other agent has
utility $q_0$ and no chores. Its value for agent 1's bundle after
deleting a good is at most $q_0+\theta-1\le q_0$, using
$\lambda_i\ge\lambda_1$. All remaining good-deletion comparisons
are immediate from the identical $(q_0,0)$ bundles; if $q_0=0$,
those empty targets have no good to delete. PO follows from
Lemma~\ref{lem:mx-po}, since only agent 1 holds chores.
\end{proof}

\paragraph{The minimal transfer}
Assume $\tau\ge1$. Let $\mathcal{K}=\{2,\ldots,\tau+1\}$ and
$\mathcal{E}=\{\tau+2,\ldots,n\}$. The latter set may be empty. For each
nonnegative integer $w$, balance $w$ chores over $\mathcal{K}$, giving
extra chores to smaller indices. Let the resulting counts be
\begin{equation}\label{eq:mx-balancing}
 \sum_{i\in \mathcal{K}}b_i(w)=w,\qquad
 b_i(w)\in\{\floor{w/\tau},\ceil{w/\tau}\}.
\end{equation}
Choose the least nonnegative integer $w$ satisfying
\begin{equation}\label{eq:mx-stop}
 C\ge\lambda_1\bigl(m_B-w-\floor{w/\tau}-1\bigr).
\end{equation}
The fixed order is only for determinism; any balanced remainder works.

The stopping condition follows directly from the desired comparison.
If the center keeps $s=m_B-w$ chores, its utility after deleting
an own chore is $q_0+C+1-\lambda_1(s-1)$. Among extra-good recipients,
a bundle with the fewest chores is most attractive to it; that
count is $\floor{w/\tau}$. The hardest comparison is therefore
\[
 q_0+C+1-\lambda_1(s-1)
 \ge q_0+1-\lambda_1\floor{w/\tau}.
\]
Cancelling $q_0+1$ gives exactly \eqref{eq:mx-stop}. Minimality
also provides a strict inequality at $w-1$, which controls
the comparisons in the reverse direction.

\begin{lemma}[Feasibility of the minimal transfer]\label{lem:mx-feasible}
The least nonnegative integer satisfying \eqref{eq:mx-stop} exists
and is at most $w_{\rm bal}=m_B-\ceil{m_B/(\tau+1)}$.
It is given explicitly by
\begin{equation}\label{eq:mx-closed}
 \begin{aligned}
 D&=\max\{0,m_B-1-\floor{C/\lambda_1}\},\\
 w&=D-\floor{D/(\tau+1)}.
 \end{aligned}
\end{equation}
For this integer, the retained central count $s=m_B-w$ is positive
and at least every count $b_i(w)$.
\end{lemma}
\begin{proof}
The bracket in \eqref{eq:mx-stop} is integral. Dividing by
$\lambda_1>0$ and taking the floor therefore makes the condition
equivalent to $w+\floor{w/\tau}\ge D$. Write
$D=(\tau+1)\chi+e$, where $0\le e\le\tau$. The formula for $w$ in the lemma
gives $w=\tau \chi+e$. If $e<\tau$, then
$w+\floor{w/\tau}=D$; if $e=\tau$, it equals $D+1$.
For $w>0$, at $w-1$ the value is $D-1$ when $e>0$, and $D-2$
when $e=0$. Thus $w$ satisfies the condition and every smaller
nonnegative integer fails, since the left side is strictly increasing.
For $D=0$, $w=0$ is immediate.

Put $w_{\rm bal}=m_B-\ceil{m_B/(\tau+1)}$. Write
$m_B=(\tau+1)\chi+e$ with $0\le e\le \tau$. If $e=0$, then at
$w_{\rm bal}$ the central agent and all $\tau$ others have $\chi$
chores. The bracket in \eqref{eq:mx-stop} is $-1$. If $e>0$,
the central agent retains $\chi+1$ chores and the other counts are
$\chi$ or $\chi+1$, with at least one equal to $\chi$ because $e-1<\tau$.
The bracket is then zero. Since $C\ge0$, the stopping inequality
holds at $w_{\rm bal}$ in both cases, proving existence with
$0\le w\le w_{\rm bal}$.

At $w_{\rm bal}$ the central count is at least every other
count. As $w$ decreases, $m_B-w$ increases and $\ceil{w/\tau}$
does not increase. Thus throughout the permitted range,
with $s=m_B-w$, we have
\begin{equation}\label{eq:mx-largest}
 s\ge\ceil{m_B/(\tau+1)}\ge1,
 \qquad s\ge\ceil{w/\tau}.
\end{equation}
In particular the central agent always retains a chore.
\end{proof}

\begin{lemma}[Minimality inequality]\label{lem:mx-minimality}
If $w>0$ and $\eta=\ceil{w/\tau}$, then
\begin{equation}\label{eq:mx-minimal}
 C<\lambda_1(s-\eta+1),\qquad s-\eta+1\ge1.
\end{equation}
This holds independently of the outcome of the small-load test.
\end{lemma}
\begin{proof}
The stopping inequality fails at $w-1$. Consequently
\[
 C<\lambda_1\bigl(s-\floor{(w-1)/\tau}\bigr)
   =\lambda_1(s-\eta+1).
\]
Here $\floor{(w-1)/\tau}=\ceil{w/\tau}-1=\eta-1$. The lower bound
$s-\eta+1\ge1$ follows from \eqref{eq:mx-largest}.
\end{proof}

\paragraph{The two candidate allocations}
Define
\begin{equation}\label{eq:mx-x}
 X_1=(q_0+C+1,s),\qquad
 X_i=\begin{cases}
 (q_0+1,b_i(w)),&i\in \mathcal{K},\\
 (q_0,0),&i\in \mathcal{E}.
 \end{cases}
\end{equation}
The total number of goods is
$q_0+C+1+\tau(q_0+1)+(n-\tau-1)q_0=nq_0+C+1+\tau=m_A$.
The chores sum to $s+w=m_B$. All counts are nonnegative.
Furthermore,
\begin{equation}\label{eq:mx-own-central}
 v_1(X_1)=q_0+C+1-\lambda_1(m_B-w)
         =q_0+\theta+\lambda_1w\ge q_0.
\end{equation}
If $\lambda_i b_i(w)<1$ for every $i\in \mathcal{K}$, return $X$.
Otherwise return
\begin{equation}\label{eq:mx-y}
 Y_1=(q_0+C+2,m_B),\qquad
 Y_i=\begin{cases}
 (q_0+1,0),&2\le i\le \tau,\\
 (q_0,0),&i\ge \tau+1.
 \end{cases}
\end{equation}
For $\tau=1$, the first range on the right is empty. Compared with
$X$, the fallback assigns all chores and the extra good of
agent $\tau+1$ to agent 1, so its feasibility and completeness
follow as well. The small-load test selects between these two
complete allocations; PO will be proved separately for each.

\begin{table*}[t]
\caption{The two direct-branch candidates for $\tau\ge1$. The row $2\le i\le \tau$ is empty at $\tau=1$. Candidate $X$ is returned only under the small-load test; otherwise the output is $Y$.}
\label{tab:mx-candidates}
\centering
\begin{tabular}{@{}lll@{}}
\toprule
Agent group & First candidate $X$ & Fallback $Y$\\
\midrule
$1$ & $(q_0+C+1,m_B-w)$ & $(q_0+C+2,m_B)$\\
$2,\ldots,\tau$ & $(q_0+1,b_i(w))$ & $(q_0+1,0)$\\
$\tau+1$ & $(q_0+1,b_{\tau+1}(w))$ & $(q_0,0)$\\
$\tau+2,\ldots,n$ & $(q_0,0)$ & $(q_0,0)$\\
\bottomrule
\end{tabular}
\end{table*}

\paragraph{When all noncentral loads are small}
\begin{lemma}[First candidate]\label{lem:mx-first}
If $\lambda_i b_i(w)<1$ for every $i\in \mathcal{K}$, the allocation
$X$ in \eqref{eq:mx-x} is EFX and PO.
\end{lemma}
\begin{proof}
PO follows from Lemma~\ref{lem:mx-po}. For the EFX comparisons,
write $b_i=b_i(w)$ in $\mathcal{K}$ and $b_i=0$ in $\mathcal{E}$.

\par\noindent\emph{Agent 1 compares with $\mathcal{E}.\quad$}
Its own utility is at least $q_0$ by \eqref{eq:mx-own-central},
and every target in $\mathcal{E}$ has value $q_0$. Thus agent 1
does not envy this group and satisfies both deletion inequalities.

\par\noindent\emph{Agent 1 compares with $\mathcal{K}.\quad$}
After deleting an own chore, the required comparison with
$i\in \mathcal{K}$ is
\[
 q_0+C+1-\lambda_1(s-1)\ge q_0+1-\lambda_1b_i.
\]
This is equivalent to $C\ge\lambda_1(s-b_i-1)$ and follows
from \eqref{eq:mx-stop}, since $b_i\ge\floor{w/\tau}$.
If $\lambda_1\le1$, it also gives good-deletion EFX:
\[
 v_1(X_1)\ge v_1(X_i)-\lambda_1\ge v_1(X_i)-1.
\]
If $\lambda_1>1$, identity \eqref{eq:mx-identity} yields
\[
 C-\lambda_1(m_B-1)=\theta+\lambda_1-1>0.
\]
The stopping inequality already holds at $w=0$, so minimality
makes $w=0$. Agent 1 then has utility $q_0+\theta\ge q_0$, and
every bundle in $\mathcal{K}$ has utility $q_0$ after deleting its extra
good. This proves the good-deletion comparisons in this case too.

\par\noindent\emph{Comparisons within $\mathcal{K}\cup\mathcal{E}$}.\quad
An agent $i\in \mathcal{K}$ has
\[
 v_i(X_i)=q_0+1-\lambda_i b_i>q_0.
\]
Every bundle of an agent in $\mathcal{K}$ is worth at most $q_0$ after
deleting a good, to any evaluator. Bundles in $\mathcal{E}$ are worth
$q_0$ even before a deletion. This proves all good-deletion
comparisons with an evaluator in $\mathcal{K}$, and shows that such an
agent does not envy any agent in $\mathcal{E}$. For own-chore deletions
between $i,j\in \mathcal{K}$, balancedness gives $b_i-1\le b_j$, hence
\[
 q_0+1-\lambda_i(b_i-1)\ge q_0+1-\lambda_i b_j.
\]
Each agent in $\mathcal{E}$ has utility $q_0$ and no chores. It values
every bundle in $\mathcal{K}$ at most $q_0$ after deleting a good, and
the comparisons within $\mathcal{E}$ are immediate.

\par\noindent\emph{Other agents compare with agent 1 when $w=0$}.\quad
They have no chores. For every $i\ge2$, their value of the
central bundle after deleting a good is at most
\[
 q_0+C-\lambda_1m_B=q_0+\theta-1\le q_0.
\]
Their own utilities are $q_0$ or $q_0+1$, so good-deletion EFX
holds. There is no own-chore test for these agents.

\par\noindent\emph{Other agents compare with agent 1 when $w>0$}.\quad
Set $\eta=\ceil{w/\tau}\ge1$. Lemma~\ref{lem:mx-minimality}
gives $C<\lambda_1(s-\eta+1)$, with $s-\eta+1\ge1$.

For $i\in \mathcal{K}$ with $b_i>0$, the inequalities $b_i\le \eta$
and $\lambda_i\ge\lambda_1$ give
\begin{equation}\label{eq:mx-other-chore}
 C<\lambda_i(s-b_i+1).
\end{equation}
Rearranging, this is precisely the strict chore-deletion comparison
\[
 q_0+1-\lambda_i(b_i-1)>q_0+C+1-\lambda_i s.
\]
The small-load condition and $b_i\ge1$ imply $\lambda_i<1$.
Therefore \eqref{eq:mx-other-chore} also gives
\begin{align*}
 C-1&<\lambda_i(s-b_i+1)-1\\
    &<\lambda_i(s-b_i),
\end{align*}
which implies
$q_0+1-\lambda_i b_i\ge q_0+C-\lambda_i s$, the required
good-deletion comparison with the central bundle.

Finally suppose $i\ge2$ has $b_i=0$. Since $\eta\ge1$, equation
\eqref{eq:mx-minimal} implies $C<\lambda_1s\le\lambda_i s$.
The central bundle after deleting a good has value
$q_0+C-\lambda_i s<q_0$. The evaluating agent's own utility is
$q_0$ if it belongs to $\mathcal{E}$ and $q_0+1$ if it belongs to $\mathcal{K}$.
Its good-deletion condition follows; it has no own chore to
delete. Hence $X$ is EFX.
\end{proof}

\paragraph{When a noncentral load reaches one}
We next show that failure of the small-load test supplies the
strict inequality needed by the fallback.

\begin{lemma}[Integral transfer bound]\label{lem:mx-bound}
Whenever $w>0$ and $\eta=\ceil{w/\tau}$, we have
\begin{equation}\label{eq:mx-bound}
 \eta(C+1)<m_B.
\end{equation}
\end{lemma}
\begin{proof}
We have $w\ge \tau(\eta-1)+1$. Let $J=(\tau+1)(\eta-1)+1$. From
\eqref{eq:mx-minimal},
\begin{align*}
 C&<\lambda_1(m_B-w-\eta+1)\\
  &\le\lambda_1(m_B-J).
\end{align*}
Since $C\ge0$ and $\lambda_1>0$, the strict upper bound
forces $m_B-J>0$. The definition of $\theta$ in \eqref{eq:mx-parameters} and
$\theta\ge0$ yield $\lambda_1\le(C+1)/m_B$. Therefore
\[
 C<\frac{C+1}{m_B}(m_B-J).
\]
Multiplying by $m_B$ and cancelling $Cm_B$ gives
$J(C+1)<m_B$. Finally $J-\eta=\tau(\eta-1)\ge0$, proving
\eqref{eq:mx-bound}.
\end{proof}

\begin{lemma}[Fallback candidate]\label{lem:mx-fallback}
Suppose $\lambda_jb_j(w)\ge1$ for an agent $j\in\mathcal K$.
Then the allocation $Y$ in \eqref{eq:mx-y} is EFX and PO.
\end{lemma}
\begin{proof}
Suppose some $j\in \mathcal{K}$ has $\lambda_jb_j\ge1$. This implies
$w>0$ and $1\le b_j\le \eta$. Agent $\tau+1$ has the largest
ratio among $\mathcal{K}$, so
\[
 \lambda_{\tau+1}\ge\lambda_j\ge1/b_j\ge1/\eta.
\]
Together with \eqref{eq:mx-bound}, this gives
\begin{equation}\label{eq:mx-tail}
 \lambda_{\tau+1}m_B\ge m_B/\eta>C+1.
\end{equation}

The sorted order extends this bound to every $i\ge\tau+1$,
regardless of which agent fails the small-load test. This allows
the fallback to take the extra good from agent $\tau+1$.

\par\noindent\emph{Pareto optimality and EFX of the fallback}.\quad
In $Y$ from \eqref{eq:mx-y}, no agent other than 1 has chores.
Lemma~\ref{lem:mx-po} therefore proves PO. Agent 1's utility is
\[
 v_1(Y_1)=q_0+C+2-\lambda_1m_B=q_0+\theta+1.
\]
All other bundles consist of $q_0$ or $q_0+1$ goods, so this agent
does not envy anyone and satisfies both deletion tests.

For an agent $2\le i\le \tau$, own utility is $q_0+1$.
Its value of the central bundle after deleting a good satisfies
\[
 q_0+C+1-\lambda_i m_B
 \le q_0+C+1-\lambda_1m_B=q_0+\theta<q_0+1.
\]
For an agent $i\ge \tau+1$, own utility is $q_0$, and the sorted
order with \eqref{eq:mx-tail} gives
\[
 q_0+C+1-\lambda_i m_B<q_0.
\]
All good-deletion comparisons toward agent 1 therefore hold.
Between noncentral agents, the counts of goods differ
by at most one, and no chores occur. Their good-deletion
conditions follow directly and their own-chore conditions are
vacuous. Hence $Y$ is EFX and PO.
\end{proof}

\paragraph{A numerical example of the two outcomes}
Let $n=3$, $m_A=7$, $m_B=8$, and $\lambda_1=1/4$.
Two goods compensate agent 1 for all chores, and the remaining
five goods give $q_0=1$ and $\tau=2$. Thus $C=1$, $\theta=0$,
and the initial allocation is
\[
 ((3,8),(2,0),(2,0)).
\]
Agent 1 has utility 1; removing an own chore increases it to
$5/4$, still below the value 2 of either other bundle.
The stopping condition becomes
\[
 1\ge\tfrac14(7-w-\floor{w/2}).
\]
It fails for $w=0,1$ and holds for $w=2$. The first candidate is
\[
 X=((3,6),(2,1),(2,1)).
\]
With $\lambda=(1/4,1/2,3/4)$, both noncentral loads are less
than one, so $X$ is returned. Agent 1's own-chore comparison
is tight: both sides equal $7/4$.

If instead $\lambda=(1/4,1/2,1)$, the third agent's tentative
load is one. The algorithm returns all chores to agent 1 and
moves the third agent's extra good there, giving
\[
 Y=((4,8),(2,0),(1,0)).
\]
Its owners' utilities are $(2,2,1)$. Agent 1 does not envy the
others; the other agents find its chore-heavy bundle unattractive.
This example illustrates why the last extra-good recipient,
whose ratio is largest in $\mathcal K$, gives up the extra good.

\paragraph{Completion of the proof of Theorem~\ref{thm:mixed}}
If the total utility at agent 1 is negative, the auxiliary goods
allocation exists by the two-type goods theorem, and
Lemmas~\ref{lem:mx-capacity} and~\ref{lem:mx-complement} prove
that the returned mixed allocation is complete, EFX, and PO.
Otherwise the compensation parameters are nonnegative integers
where required. If $\tau=0$, Lemma~\ref{lem:mx-zero} applies.
If $\tau\ge1$, Lemma~\ref{lem:mx-feasible} gives a transfer
with $0\le w\le m_B$ and balanced nonnegative recipient counts.
Both candidates are complete. The small-load test selects exactly
the hypothesis of Lemma~\ref{lem:mx-first} or of
Lemma~\ref{lem:mx-fallback}, respectively.
These alternatives exhaust all inputs. Positive normalization
and restoring the agent labels preserve EFX and PO.
It remains to bound the number of operations.

\subsection{Running Time and Bundle Structure}\label{sec:mx-runtime}
Formula~\eqref{eq:mx-closed} computes $w$ in a constant number of
steps. Balancing, the small-load test, and writing the
$n$ output pairs take $O(n)$ time. Including sorting,
the direct branch takes $O(n\log n)$ time.

The complement branch invokes the two-type goods algorithm of
Davidiuk et al.~\citeyearpar[Theorem 5]{DavidiukEtAl2026}. With preprocessing,
that algorithm takes $O(n\log n+\log m')$ time,
where $m'=m_A+(n-1)m_B$. Its input and output are compressed: split
and reallocation counts are specified by a constant number of balanced
segments, rather than by listing each item. Expand these segments into
$n$ pairs and apply $b_i=m_B-\zeta_i$ in $O(n)$ operations. The goods
algorithm may internally swap its types; undo its preprocessing first,
so that $\zeta_i$ again counts the auxiliary $B^\dagger$ goods, and finally restore
the original mixed agent labels. Since $m'\le nm$ for $m=m_A+m_B$,
both mixed branches run in time
\begin{equation}\label{eq:mx-runtime}
 O\bigl(n\log n+\log m\bigr).
\end{equation}

\paragraph{Concentration of chores}
The fallback gives every chore to agent 1; the first candidate guarantees
only that its chore count is at least each other individual count.
Thus EFX and PO allow a highly unequal distribution of chore counts
in this model.

\begin{corollary}\label{cor:mixed-four}
In the objective mixed setting of Theorem~\ref{thm:mixed}, if some
agent assigns nonnegative utility to the entire set,
there is an EFX+PO allocation with at most four distinct pairs
of item counts.
\end{corollary}
\begin{proof}
The lowest-ratio agent also assigns nonnegative utility to the
entire set, so the direct branch applies. In $X$, the possible
bundles are the central bundle, $(q_0+1,\floor{w/\tau})$,
$(q_0+1,\ceil{w/\tau})$, and $(q_0,0)$. There are at most four
distinct pairs even if some coincide or some groups are empty.
In $Y$ there are at most three, and for $\tau=0$ at most two.
\end{proof}
\else
\section{One Type of Goods and One Type of Chores}\label{sec:mixed}
There are $m_A$ goods of type $A$ and $m_B$ chores of type $B$.
Every agent has additive utilities $v_i(A)=\alpha_i>0$ and
$v_i(B)=-\beta_i<0$, which are maximized. Agents thus agree on
the signs, but not necessarily the relative values.
Complete allocations are again integer pairs $X_i=(a_i,b_i)$
summing to the available stocks.
We use the EFX notion from Definition~\ref{def:mixed-efx}.

An allocation is PO if no complete reallocation weakly increases
every agent's utility and strictly increases at least one.

\paragraph{Normalization}
Divide agent $i$'s utilities by $\alpha_i$ and sort agents by
$\lambda_i=\beta_i/\alpha_i$, retaining their original labels.
As before, positive rescaling preserves EFX and PO. Henceforth,
\[
 v_i(a,b)=a-\lambda_i b,\qquad
 0<\lambda_1\le\cdots\le\lambda_n.
\]
In this notation the two requirements in Definition~\ref{def:mixed-efx}
are exactly
\begin{align}
 v_i(X_i)&\ge v_i(X_j)-1 &&\text{if }a_j>0,
       \label{eq:mx-good}\\
 v_i(X_i)+\lambda_i&\ge v_i(X_j) &&\text{if }b_i>0.
       \label{eq:mx-chore}
\end{align}
We refer to their conjunction simply as EFX throughout this section.

As before, the trivial cases are handled by balanced counts;
we assume $n\ge2$ and $m_A,m_B\ge1$.

\paragraph{A sufficient condition for PO}
Agent 1 dislikes chores least relative to a good. Suppose every
other agent's entire chore load costs less than one good.
Such an agent cannot give up a good in any Pareto improvement,
even if relieved of all its chores. Conservation then leaves
no way to improve agent 1 without hurting someone else.

\begin{lemma}[Small-load certificate]\label{lem:mx-po}
If a complete allocation satisfies $\lambda_i b_i<1$ for every
$i\ge2$, it is PO. There is no bound on $b_1$.
\end{lemma}
\begin{proof}
Let $X$ be such an allocation and let $Y$ be a complete
reallocation weakly improving every agent.
Write $\Delta a_i=a_i(Y)-a_i(X)$ and similarly $\Delta b_i$.
If $i\ge2$ lost a good, then
\[
 \Delta a_i-\lambda_i\Delta b_i
 \le-1+\lambda_i b_i<0,
\]
a contradiction. Hence $\Delta a_i\ge0$ for $i\ge2$, and
\begin{equation}\label{eq:app-mx-delta-chain}
 \Delta b_i\le\Delta a_i/\lambda_i
             \le\Delta a_i/\lambda_1.
\end{equation}
Conservation and agent 1's weak improvement give
\[
 \sum_{i\ge2}\Delta a_i
 \le\lambda_1\sum_{i\ge2}\Delta b_i
 \le\sum_{i\ge2}\Delta a_i.
\]
Equality holds throughout. Each nonnegative term
$\Delta a_i/\lambda_1-\Delta b_i$ therefore vanishes;
both inequalities in \eqref{eq:app-mx-delta-chain} are equalities.
Thus $\Delta a_i=\lambda_i\Delta b_i$ for $i\ge2$, and equality
in agent 1's condition gives the same for that agent.
No utility increases strictly, proving PO.
\end{proof}

\paragraph{The construction}
We choose between two methods according to the utility
$m_A-\lambda_1m_B$ of the whole set at agent 1.
If it is negative, we represent each agent's chores by the
chores it does not receive and apply the two-type goods theorem.
Otherwise we construct the allocation directly, using the
small-load certificate to obtain PO.

\subsection{Complementing Chores into Goods}\label{sec:mx-complement}
Suppose $m_A\le\lambda_1m_B$. This includes equality, although
Algorithm~\ref{alg:mixed} chooses the direct branch there.
For a mixed allocation, define
\[
 \zeta_i=m_B-b_i.
\]
The number $\zeta_i$ counts the chores that agent $i$ does not
receive. Each physical chore is absent from exactly $n-1$
bundles, so these counts satisfy
\[
 \sum_i\zeta_i=(n-1)m_B.
\]
Moreover,
\[
 a_i-\lambda_i b_i
 =a_i+\lambda_i\zeta_i-\lambda_i m_B.
\]
For each evaluator, replacing assigned chores by their complement
therefore changes utility by a constant and turns the second
type into a positive type.

Apply the two-type goods algorithm of
Davidiuk et al.~\citeyearpar{davidiuk-two-goods26} to an auxiliary
instance with $m_A$ goods $A$, $(n-1)m_B$ goods $B^\dagger$, and
utilities $w_i(a,\zeta)=a+\lambda_i\zeta$. It returns an EFX+PO
allocation $Z_i=(a_i,\zeta_i)$.
To recover chores, we need $b_i=m_B-\zeta_i\ge0$.
The auxiliary problem has no capacity constraints; the next
lemma supplies this bound.

\begin{lemma}[Capacity of the auxiliary allocation]\label{lem:mx-capacity}
For $n\ge2$, $m_A,m_B\ge1$, and $\lambda_1\ge m_A/m_B$,
every EFX allocation of the auxiliary instance has
$\zeta_i\le m_B$ for all $i$.
\end{lemma}
\begin{proof}
Suppose instead that $\zeta_h\ge m_B+1$. For any
$i\ne h$, goods-EFX after deleting a $B^\dagger$ from $Z_h$ gives
\[
 a_i+\lambda_i \zeta_i
 \ge a_h+\lambda_i(\zeta_h-1)\ge\lambda_i m_B.
\]
Thus $a_i/\lambda_i+\zeta_i\ge m_B$ for all $i\ne h$; for $h$
the same expression is at least $m_B+1$. Summing gives a value
strictly greater than $nm_B$. On the other hand,
\begin{align*}
 \sum_i a_i/\lambda_i+\sum_i \zeta_i
 &\le\frac{m_A}{\lambda_1}+(n-1)m_B\\
 &\le nm_B,
\end{align*}
a contradiction. This also proves the bound at
$\lambda_1=m_A/m_B$.
\end{proof}

\begin{lemma}[Complement reduction]\label{lem:mx-complement}
Under the assumptions of Lemma~\ref{lem:mx-capacity}, if $Z$ is
a complete EFX and PO allocation of the auxiliary goods instance,
then $X_i=(a_i,m_B-\zeta_i)$ is a complete EFX and PO allocation
of the mixed instance.
\end{lemma}
\begin{proof}
The capacity bound makes every $b_i$ nonnegative, with
$\sum_i b_i=m_B$. For every evaluator $i$ and
every bundle $j$,
\begin{equation}\label{eq:mx-affine}
 v_i(X_j)=w_i(Z_j)-\lambda_i m_B.
\end{equation}
Every feasible mixed reallocation also has nonnegative
complements summing to $(n-1)m_B$. By \eqref{eq:mx-affine},
a Pareto improvement would induce one for $Z$, proving PO.

If $a_j>0$, goods-EFX gives $w_i(Z_i)\ge w_i(Z_j)-1$;
subtracting the common constant proves good-deletion EFX.
For chore-deletion EFX, suppose $b_i>0$ and $j\ne i$.
Then $b_j\le m_B-1$, so $\zeta_j\ge1$. Deleting one
$B^\dagger$ from $Z_j$ gives
\[
 w_i(Z_i)\ge w_i(Z_j)-\lambda_i.
\]
By \eqref{eq:mx-affine}, this is
$v_i(X_i)+\lambda_i\ge v_i(X_j)$, as required.
Thus an own chore guarantees that the corresponding auxiliary
deletion is available in every other bundle.
\end{proof}

\subsection{A Direct Construction}\label{sec:mx-direct}
Assume $m_A-\lambda_1m_B\ge0$.
We can compensate agent 1 for all chores with goods and share
the remaining goods almost equally.

The number of reserved goods is
\[
 C+1=\ceil{\lambda_1m_B}.
\]
It is positive, so $C\ge0$, and it is at most $m_A$.
Divide the remaining number of goods by $n$:
\begin{equation}\label{eq:mx-parameters}
 \begin{aligned}
 q_0&=\floor{\frac{m_A-(C+1)}{n}},\\
 \tau&=m_A-(C+1)-nq_0,\qquad
 \theta=C+1-\lambda_1m_B.
 \end{aligned}
\end{equation}
Thus $q_0\ge0$, $0\le\tau\le n-1$, and $0\le\theta<1$.
Give every agent $q_0$ goods, give one extra good to agents
$2,\ldots,\tau+1$, and give the reserved $C+1$ goods to agent 1.
Agent 1 also receives all $m_B$ chores, giving it utility
$q_0+\theta$. The others have utility $q_0+1$ or $q_0$ and no chores.

Agent 1 does not envy a baseline-only bundle, and deleting the
extra good of any other agent already removes its envy. The
possible defect is its own-chore deletion: the gain $\lambda_1$
from removing one chore may not bridge the gap to $q_0+1$.
We will transfer the minimum number of chores needed to fix
these comparisons, balanced among the extra-good recipients.

\begin{lemma}[No extra-good recipients]\label{lem:mx-zero}
If $\tau=0$, the initial allocation is EFX and PO.
\end{lemma}

\begin{proof}
Give $(m_A-(n-1)q_0,m_B)$ to agent 1 and $(q_0,0)$ to every other
agent. Agent 1's utility is $q_0+\theta\ge q_0$, so it envies
nobody and satisfies both deletion tests. Each other agent has
utility $q_0$ and no chores. Its value for agent 1's bundle after
deleting a good is at most $q_0+\theta-1\le q_0$, using
$\lambda_i\ge\lambda_1$. All remaining good-deletion comparisons
are immediate from the identical $(q_0,0)$ bundles; if $q_0=0$,
those empty targets have no good to delete. PO follows from
Lemma~\ref{lem:mx-po}, since only agent 1 holds chores.
\end{proof}
\paragraph{The minimal transfer}
Assume $\tau\ge1$. Let $\mathcal{K}=\{2,\ldots,\tau+1\}$ and
$\mathcal{E}=\{\tau+2,\ldots,n\}$. The latter set may be empty. For each
nonnegative integer $w$, balance $w$ chores over $\mathcal{K}$, giving
extra chores to smaller indices. Let the resulting counts be
\begin{equation}\label{eq:mx-balancing}
 \sum_{i\in \mathcal{K}}b_i(w)=w,\qquad
 b_i(w)\in\{\floor{w/\tau},\ceil{w/\tau}\}.
\end{equation}
Choose the least nonnegative integer $w$ satisfying
\begin{equation}\label{eq:mx-stop}
 C\ge\lambda_1\bigl(m_B-w-\floor{w/\tau}-1\bigr).
\end{equation}
Balancing with a fixed index order makes the construction deterministic;
the proof below applies to any distribution of the remainder.

The stopping condition follows directly from the desired comparison.
If the center keeps $s=m_B-w$ chores, its utility after deleting
an own chore is $q_0+C+1-\lambda_1(s-1)$. Among extra-good recipients,
a bundle with the fewest chores is most attractive to it; that
count is $\floor{w/\tau}$. The hardest comparison is therefore
\[
 q_0+C+1-\lambda_1(s-1)
 \ge q_0+1-\lambda_1\floor{w/\tau}.
\]
Cancelling $q_0+1$ gives exactly \eqref{eq:mx-stop}.
When $w>0$, minimality gives a strict inequality at $w-1$,
which controls the comparisons in the reverse direction.

\begin{lemma}[Feasibility of the minimal transfer]\label{lem:mx-feasible}
The least nonnegative integer satisfying \eqref{eq:mx-stop} exists
and is at most $w_{\rm bal}=m_B-\ceil{m_B/(\tau+1)}$.
It equals $D-\floor{D/(\tau+1)}$, where
$D=\max\{0,m_B-1-\floor{C/\lambda_1}\}$.
For this integer, the retained central count $s=m_B-w$ is positive
and at least every count $b_i(w)$.
\end{lemma}

\begin{proof}
The bracket in \eqref{eq:mx-stop} is integral. Dividing by
$\lambda_1>0$ and taking the floor therefore makes the condition
equivalent to $w+\floor{w/\tau}\ge D$. Write
$D=(\tau+1)\chi+e$, where $0\le e\le\tau$. The formula for $w$ in the lemma
gives $w=\tau \chi+e$. If $e<\tau$, then
$w+\floor{w/\tau}=D$; if $e=\tau$, it equals $D+1$.
For $w>0$, at $w-1$ the value is $D-1$ when $e>0$, and $D-2$
when $e=0$. Thus $w$ satisfies the condition and every smaller
nonnegative integer fails, since the left side is strictly increasing.
For $D=0$, $w=0$ is immediate.

Put $w_{\rm bal}=m_B-\ceil{m_B/(\tau+1)}$. Write
$m_B=(\tau+1)\chi+e$ with $0\le e\le \tau$. If $e=0$, then at
$w_{\rm bal}$ the central agent and all $\tau$ others have $\chi$
chores. The bracket in \eqref{eq:mx-stop} is $-1$. If $e>0$,
the central agent retains $\chi+1$ chores and the other counts are
$\chi$ or $\chi+1$, with at least one equal to $\chi$ because $e-1<\tau$.
The bracket is then zero. Since $C\ge0$, the stopping inequality
holds at $w_{\rm bal}$ in both cases, proving existence with
$0\le w\le w_{\rm bal}$.

At $w_{\rm bal}$ the central count is at least every other
count. As $w$ decreases, $m_B-w$ increases and $\ceil{w/\tau}$
does not increase. Thus throughout the permitted range,
with $s=m_B-w$, we have
\begin{equation}\label{eq:mx-largest}
 s\ge\ceil{m_B/(\tau+1)}\ge1,
 \qquad s\ge\ceil{w/\tau}.
\end{equation}
In particular the central agent always retains a chore.
\end{proof}
\begin{lemma}[Minimality inequality]\label{lem:mx-minimality}
If $w>0$ and $\eta=\ceil{w/\tau}$, then
\begin{equation}\label{eq:mx-minimal}
 C<\lambda_1(s-\eta+1),\qquad s-\eta+1\ge1.
\end{equation}
This holds independently of the outcome of the small-load test.
\end{lemma}

\begin{proof}
The stopping inequality fails at $w-1$. Consequently
\[
 C<\lambda_1\bigl(s-\floor{(w-1)/\tau}\bigr)
   =\lambda_1(s-\eta+1).
\]
Here $\floor{(w-1)/\tau}=\ceil{w/\tau}-1=\eta-1$. The lower bound
$s-\eta+1\ge1$ follows from \eqref{eq:mx-largest}.
\end{proof}
\paragraph{The two candidate allocations}
Define
\begin{equation}\label{eq:mx-x}
 X_1=(q_0+C+1,s),\qquad
 X_i=\begin{cases}
 (q_0+1,b_i(w)),&i\in \mathcal{K},\\
 (q_0,0),&i\in \mathcal{E}.
 \end{cases}
\end{equation}
Both counts sum to the available stocks, and agent 1's utility
is $q_0+\theta+\lambda_1w\ge q_0$.
If $\lambda_i b_i(w)<1$ for every $i\in \mathcal{K}$, return $X$.
Otherwise return
\begin{equation}\label{eq:mx-y}
 Y_1=(q_0+C+2,m_B),\qquad
 Y_i=\begin{cases}
 (q_0+1,0),&2\le i\le \tau,\\
 (q_0,0),&i\ge \tau+1.
 \end{cases}
\end{equation}
For $\tau=1$, the first range on the right is empty. Compared with
$X$, the fallback assigns all chores and the extra good of
agent $\tau+1$ to agent 1, so its feasibility and completeness
follow as well.

\paragraph{When all noncentral loads are small}
\begin{lemma}[First candidate]\label{lem:mx-first}
If $\lambda_i b_i(w)<1$ for every $i\in \mathcal{K}$, the allocation
$X$ in \eqref{eq:mx-x} is EFX and PO.
\end{lemma}
\begin{proof}
PO follows from Lemma~\ref{lem:mx-po}. For the EFX comparisons,
write $b_i=b_i(w)$ in $\mathcal{K}$ and $b_i=0$ in $\mathcal{E}$.
Agent 1's utility satisfies
\begin{equation}\label{eq:mx-own-central}
 v_1(X_1)=q_0+\theta+\lambda_1w\ge q_0.
\end{equation}

\par\noindent\emph{Agent 1 compares with $\mathcal{E}.\quad$}
Its own utility is at least $q_0$ by \eqref{eq:mx-own-central},
and every target in $\mathcal{E}$ has value $q_0$. Thus agent 1
does not envy this group and satisfies both deletion inequalities.

\par\noindent\emph{Agent 1 compares with $\mathcal{K}.\quad$}
After deleting an own chore, the required comparison with
$i\in \mathcal{K}$ is
\[
 q_0+C+1-\lambda_1(s-1)\ge q_0+1-\lambda_1b_i.
\]
This is equivalent to $C\ge\lambda_1(s-b_i-1)$ and follows
from \eqref{eq:mx-stop}, since $b_i\ge\floor{w/\tau}$.
After deleting a good from a bundle in $\mathcal K$, its value
to agent 1 is $q_0-\lambda_1b_i\le q_0$.
Since $v_1(X_1)\ge q_0$ by \eqref{eq:mx-own-central},
the good-deletion comparisons hold as well.

\par\noindent\emph{Comparisons within $\mathcal{K}\cup\mathcal{E}$}.\quad
An agent $i\in \mathcal{K}$ has
\[
 v_i(X_i)=q_0+1-\lambda_i b_i>q_0.
\]
Every bundle of an agent in $\mathcal{K}$ is worth at most $q_0$ after
deleting a good, to any evaluator. Bundles in $\mathcal{E}$ are worth
$q_0$ even before a deletion. This proves all good-deletion
comparisons with an evaluator in $\mathcal{K}$, and shows that such an
agent does not envy any agent in $\mathcal{E}$. For own-chore deletions
between $i,j\in \mathcal{K}$, balancedness gives $b_i-1\le b_j$, hence
\[
 q_0+1-\lambda_i(b_i-1)\ge q_0+1-\lambda_i b_j.
\]
Each agent in $\mathcal{E}$ has utility $q_0$ and no chores. It values
every bundle in $\mathcal{K}$ at most $q_0$ after deleting a good, and
the comparisons within $\mathcal{E}$ are immediate.

\par\noindent\emph{Other agents compare with agent 1 when $w=0$}.\quad
They have no chores. For every $i\ge2$, their value of the
central bundle after deleting a good is at most
\[
 q_0+C-\lambda_1m_B=q_0+\theta-1\le q_0.
\]
Their own utilities are $q_0$ or $q_0+1$, so good-deletion EFX
holds. There is no own-chore test for these agents.

\par\noindent\emph{Other agents compare with agent 1 when $w>0$}.\quad
Set $\eta=\ceil{w/\tau}\ge1$. Lemma~\ref{lem:mx-minimality}
gives $C<\lambda_1(s-\eta+1)$, with $s-\eta+1\ge1$.

For $i\in \mathcal{K}$ with $b_i>0$, the inequalities $b_i\le \eta$
and $\lambda_i\ge\lambda_1$ give
\begin{equation}\label{eq:mx-other-chore}
 C<\lambda_i(s-b_i+1).
\end{equation}
Rearranging, this is precisely the strict chore-deletion comparison
\[
 q_0+1-\lambda_i(b_i-1)>q_0+C+1-\lambda_i s.
\]
The small-load condition and $b_i\ge1$ imply $\lambda_i<1$.
Therefore \eqref{eq:mx-other-chore} also gives
\begin{align*}
 C-1&<\lambda_i(s-b_i+1)-1\\
    &<\lambda_i(s-b_i),
\end{align*}
which implies
$q_0+1-\lambda_i b_i\ge q_0+C-\lambda_i s$, the required
good-deletion comparison with the central bundle.

Finally suppose $i\ge2$ has $b_i=0$. Since $\eta\ge1$, equation
\eqref{eq:mx-minimal} implies $C<\lambda_1s\le\lambda_i s$.
The central bundle after deleting a good has value
$q_0+C-\lambda_i s<q_0$. The evaluating agent's own utility is
$q_0$ if it belongs to $\mathcal{E}$ and $q_0+1$ if it belongs to $\mathcal{K}$.
Its good-deletion condition follows; it has no own chore to
delete. Hence $X$ is EFX.
\end{proof}

\begin{lemma}[Integral transfer bound]\label{lem:mx-bound}
Whenever $w>0$ and $\eta=\ceil{w/\tau}$, we have
\begin{equation}\label{eq:mx-bound}
 \eta(C+1)<m_B.
\end{equation}
\end{lemma}
\begin{proof}
We have $w\ge \tau(\eta-1)+1$. Let $J=(\tau+1)(\eta-1)+1$. From
\eqref{eq:mx-minimal},
\begin{align*}
 C&<\lambda_1(m_B-w-\eta+1)\\
  &\le\lambda_1(m_B-J).
\end{align*}
Since $C\ge0$ and $\lambda_1>0$, the strict upper bound
forces $m_B-J>0$. The definition of $\theta$ in \eqref{eq:mx-parameters} and
$\theta\ge0$ yield $\lambda_1\le(C+1)/m_B$. Therefore
\[
 C<\frac{C+1}{m_B}(m_B-J).
\]
Multiplying by $m_B$ and cancelling $Cm_B$ gives
$J(C+1)<m_B$. Finally $J-\eta=\tau(\eta-1)\ge0$, proving
\eqref{eq:mx-bound}.
\end{proof}
\begin{lemma}[Fallback candidate]\label{lem:mx-fallback}
Suppose $\lambda_jb_j(w)\ge1$ for an agent $j\in\mathcal K$.
Then the allocation $Y$ in \eqref{eq:mx-y} is EFX and PO.
\end{lemma}
\begin{proof}
Set $\eta=\ceil{w/\tau}$. The failed small-load test gives $w>0$ and
$1\le b_j\le\eta$. Since $\tau+1$ has the largest ratio in
$\mathcal K$, Lemma~\ref{lem:mx-bound} yields
\begin{equation}\label{eq:mx-tail}
 \lambda_{\tau+1}\ge\lambda_j\ge1/b_j\ge1/\eta,
 \qquad \lambda_{\tau+1}m_B>C+1.
\end{equation}
This is why the fallback takes the extra good from agent
$\tau+1$, rather than from whichever agent fails the test.

Only agent 1 has chores in $Y$, so Lemma~\ref{lem:mx-po}
gives PO. Its utility is $q_0+\theta+1$, at least the value of
any other bundle. Every other agent has no own-chore test.
For $2\le i\le\tau$, its utility is $q_0+1$, while its value
for $Y_1$ after good deletion is at most
$q_0+C+1-\lambda_1m_B=q_0+\theta<q_0+1$.
For $i\ge\tau+1$, the same target is worth less than $q_0$
by \eqref{eq:mx-tail}, whereas its own utility is $q_0$.
Between noncentral agents, good counts differ by at most one.
All EFX conditions follow.
\end{proof}

\subsection{The Algorithm and the Mixed Theorem}\label{sec:mx-algorithm}
\begin{theorem}\label{thm:mixed}
For two types $A$ and $B$, where every agent values $A$
positively and $B$ negatively and valuations are additive, a complete
EFX and PO allocation exists. For $n\ge2$ and $m_A,m_B\ge1$,
Algorithm~\ref{alg:mixed}, including normalization and sorting,
finds one in $O(n\log n+\log m)$ time, where $m=m_A+m_B$.
The remaining cases are handled by balanced counts as described above.
\end{theorem}

Algorithm~\ref{alg:mixed} assumes the preprocessing above.

\begin{algorithm}[tbp]
\caption{One common good type and one common chore type}
\label{alg:mixed}
\begin{algorithmic}[1]
\Require $0<\lambda_1\le\cdots\le\lambda_n$, $n\ge2$,
$m_A,m_B\ge1$.
\If{$m_A-\lambda_1m_B<0$}
 \State Find a goods EFX+PO allocation $Z_i=(a_i,\zeta_i)$
 \Statex \hspace{\algorithmicindent} of $m_A$ goods $A$ and $(n-1)m_B$ goods $B^\dagger$,
 \Statex \hspace{\algorithmicindent} with values $1$ and $\lambda_i$.
 \State Set $X_i\gets(a_i,m_B-\zeta_i)$ for every $i$.
 \State Restore agent labels and \Return $X$.
\EndIf
\State $C\gets\ceil{\lambda_1m_B}-1$.
\State $q_0\gets\floor{(m_A-C-1)/n}$;
       $\tau\gets m_A-C-1-nq_0$.
\State Give every agent $q_0$ goods and no chores.
\State Give agent 1 another $C+1$ goods and all $m_B$ chores.
\State Give one extra good to each agent in
       $\mathcal K=\{2,\ldots,\tau+1\}$.
\State \textbf{if} $\tau=0$ \textbf{then} restore labels and \Return this allocation.
\State $D\gets\max\{0,m_B-1-\floor{C/\lambda_1}\}$.
\State $w\gets D-\floor{D/(\tau+1)}$.
\State Move $w$ chores from agent 1 to $\mathcal K$ in balanced
\Statex \hspace{\algorithmicindent} counts $b_i$, with extra chores at smaller indices.
\If{$\lambda_i b_i<1$ for every $i\in\mathcal K$}
 \State Restore labels and \Return this allocation.
\EndIf
\State Return all chores to agent 1.
\State Move one good from agent $\tau+1$ to agent 1.
\State Restore labels and \Return the resulting allocation.
\end{algorithmic}
\end{algorithm}

\begin{proof}
If $m_A<\lambda_1m_B$, the goods theorem gives a complete
EFX and PO auxiliary allocation. Lemma \ref{lem:mx-capacity}
ensures nonnegative complement counts; Lemma \ref{lem:mx-complement}
then gives completeness, EFX, and PO for the mixed allocation.

Otherwise $m_A\ge\lambda_1m_B$, and the direct construction
defines a complete initial allocation. For $\tau=0$,
Lemma \ref{lem:mx-zero} permits its return. For $\tau\ge1$,
Lemma \ref{lem:mx-feasible} validates the transfer formula and
the resulting counts of $X$. If its noncentral chore loads are
below one, Lemma \ref{lem:mx-first} gives EFX and PO.
Otherwise the final two transfers give $Y$, which is EFX and
PO by Lemma \ref{lem:mx-fallback}.


The formula for $w$ uses a constant number of operations.
Balancing, testing the small-load condition, and writing the
output take $O(n)$, so the direct branch takes $O(n\log n)$
including sorting.

The complement branch uses the goods algorithm on
$m'=m_A+(n-1)m_B\le nm$ auxiliary goods in compressed form.
Its running time is $O(n\log n+\log m')$.
Undo any type interchange in that algorithm before replacing
$\zeta_i$ by $m_B-\zeta_i$; restoring the labels and expanding
the output cost $O(n)$. Thus both branches run in
$O(n\log n+\log m)$ time.
\end{proof}


\fi

%% file: 06_conclusion.tex



\section{Conclusion and Open Questions}\label{sec:conclusion}

We proved that every instance with two types of indivisible chores
and strictly positive additive costs admits a complete EFX+PO
allocation, resolving the open question of
Aziz et al.~\citeyearpar{aziz-two-chores23}. Our proof combines a sufficient
condition for Pareto optimality with a water-filling path whose
critical transitions certify EFX. This yields an
$O(n\log n+\log m)$-time algorithm.
Together with the three type counterexamples of
He and Tao~\citeyearpar{he-tao-efx26}, the result establishes a sharp
boundary for guarantees based only on the number of chore types.

For mixed goods and chores, we obtained the same existence and
running-time guarantees when there is one common good type and
one common chore type. The proof combines a complement-count
reduction to goods with a direct construction.
Together with the two type goods result of
Davidiuk et al.~\citeyearpar{davidiuk-two-goods26}, these results settle
EFX+PO existence for two item types with nonzero additive values
and signs shared by all agents.

Several questions remain for additive chores.
Does every three-agent instance admit a complete EFX allocation?
Existence is known for at most eight chores~\citep{zhang-three-chores26},
but the case of arbitrarily many chores remains open.
A second question concerns bi-valued costs
$c_i(e)\in\{1,r\}$ for a common $r>1$.
He and Tao~\citeyearpar{he-tao-efx26} establish EFX existence for four
agents, leaving five or more agents unresolved.
The question concerns EFX alone,
since compatibility with PO can already fail.


More broadly, future work could establish new existence guarantees
for EFX and EFX+PO allocations of additive chores. Such guarantees
would clarify when EFX remains achievable despite the general
impossibility results and under what conditions fairness can be
combined with Pareto optimality.